\documentclass[final,5p,twocolumn,sort&compress,numbers]{elsarticle}
\usepackage{lmodern}
\usepackage{amsmath,amssymb,placeins,booktabs,xcolor}

\usepackage{setspace}
\PassOptionsToPackage{hyphens}{url}
\usepackage[hypertexnames=false,colorlinks=true,allcolors=blue]{hyperref}
\journal{Building and Environment}
\begin{document}
\begin{frontmatter}
\title{Directional persistence of release-height effects on scalar dispersion through a finite urban canopy}
\author[kit]{Wenkun Zhu}
\author[bit]{Shihao Liu\corref{cor1}}
\ead{liu0919@mail.ustc.edu.cn}
\cortext[cor1]{Corresponding author.}
\affiliation[kit]{organization={Engler-Bunte-Institute, Karlsruhe Institute of Technology},city={Karlsruhe},postcode={76131},country={Germany}}
\affiliation[bit]{organization={Hangzhou BitGlide Technology Co., Ltd.},city={Hangzhou},postcode={310000},country={China}}

\begin{abstract}
Accurate prediction of urban pollutant dispersion is
essential for assessing human exposure and supporting
emergency response to accidental releases. Understanding
how building-induced turbulence modifies plume development
remains challenging owing to the spatial heterogeneity
of urban flows. Here, we investigate passive-scalar
dispersion in a neutrally stratified 40-building
neighborhood using a GPU-accelerated high-order
discontinuous Galerkin method with immersed boundaries,
octree mesh refinement, and local time stepping.
A reference simulation with approximately 50 million
solution points advances $9600\,\mathrm{s}$ of physical
time in $4.05\,\mathrm{h}$ on a single NVIDIA RTX~4090 GPU.
Three upstream and four internal releases are examined.
At the reference building height, $H_{\mathrm{ref}}$,
the resolved vertical turbulent scalar flux is
predominantly upward for the lowest upstream release
and downward for the highest. At the farthest downstream
section, the lowest release produces a plume $31\%$
wider laterally than the highest release, whereas all
three vertical widths approach $1.28H_{\mathrm{ref}}$.
Within the array, raising the source reduces near-field
peak concentrations more strongly at a street location
than in a building wake. For wind incidence angles
of $\pm15^\circ$, the lateral separation between
pedestrian-level plume centroids at approximately
$15H_{\mathrm{ref}}$ downstream exceeds the prediction
based on the incident wind direction by $54\%$ for
the upstream release and falls below it by $41\%$
and $19\%$ for the street and wake releases,
respectively. These results reveal a directional
persistence of release-height effects and a
source-dependent amplification or attenuation
of plume deflection by urban buildings.
\end{abstract}

\end{frontmatter}

\section{Introduction}

The concentration of populations in urban areas makes the prediction
of airborne pollutant dispersion important for both public health and
emergency response \citep{UNDESA2025,WHO2024}. Changes in meteorological
conditions associated with climate change can also affect atmospheric
transport and dilution \citep[section 6.5]{IPCC2021}. Following an
accidental airborne release, emergency managers need timely estimates
of the plume trajectory, its arrival at populated locations and the
areas likely to experience elevated concentrations. These estimates
inform decisions about field monitoring, sheltering and evacuation
\citep{FEMA2022}. In a densely built neighbourhood, such decisions
require information at the scale of individual streets. Buildings can
redirect the plume through intersections, retain scalar in recirculating
wakes and redistribute it vertically between streets and the overlying
flow \citep{Coceal2014,Belcher2015}.

The flow near the top of a canopy is particularly important for
vertical scalar exchange. Studies of vegetation canopies have related
the shear near the canopy top to organised motions that transport
momentum and scalars between the canopy and the overlying flow
\citep{Raupach1996}. In urban arrays, variations in building height
and spacing produce additional spatial variability in this exchange.
\citet{Fuka2018} showed that the presence of a tall building can
increase or decrease vertical scalar flux depending on the position
of a ground-level source. \citet{Lim2022} identified regions of strong
vertical scalar transport associated with the rooftop shear layer
around tall buildings. These studies motivate examining vertical
fluxes together with the spatial distribution of concentration,
particularly when the release height changes the part of the flow
first encountered by the plume.

Release height also affects turbulent scalar fluxes in canonical
boundary layers. \citet{FackrellRobins1982} documented differences
between plumes from ground-level and elevated sources, including
differences in the balance of terms in the scalar-flux equations.
For a localised source at the top of a two-height model canopy,
\citet{Shig2026} found regions in the roughness sublayer where the
vertical turbulent flux opposed the flux predicted from the local
mean concentration gradient. Their quadrant analysis linked this
behaviour to unequal contributions from sweeps and ejections.
These observations motivate resolving the velocity--concentration
covariance in studies of canopy exchange. For an urban neighbourhood
with buildings of different heights, a plane at a fixed reference
height provides a common surface on which to compare this covariance
and the mean advective flux across releases.

Plume development through a finite building array also depends on how
scalar is redistributed horizontally. Flow branching at street
intersections can spread a plume laterally, and recirculating building
wakes can retain and subsequently release scalar
\citep{Coceal2014,Belcher2015}. For a tracer released upstream of a
building array, \citet{Tomas2017} showed that obstacle configuration
affects ventilation as the plume crosses successive streets.
For releases within urban-like arrays, \citet{Philips2013} reported
greater sensitivity of lateral plume characteristics to source
location than of vertical characteristics. Wind-tunnel measurements
by \citet{Retter2025} further show that dispersion depends on release
position, building arrangement and approach wind direction. Taken
together, this work motivates two related questions. How does release
height alter vertical scalar transport as an upstream plume crosses a
finite building array, and over what downstream distances do the
resulting lateral and vertical differences persist? For sources
inside the array, how does the response to raising the source vary
between a street and a building wake?

Building-resolving large-eddy simulation (LES) provides access
to the spatial and temporal evolution of velocity and scalar
concentration fields within and above urban neighbourhoods.
However, resolving building-induced flow separation, rooftop
shear layers and near-wake turbulence while retaining a
sufficiently large downstream domain imposes substantial
computational demands. These demands increase further when
multiple pollutant release configurations and long statistical
sampling periods are considered. Recent developments in
GPU-accelerated immersed-boundary LES have demonstrated the
potential of massively parallel computing for building-resolving
urban flow simulations \citep{Yang2023}.
High-order discontinuous Galerkin (DG) methods offer an
attractive framework for such computations. The Runge--Kutta
DG formulation was developed for scalar conservation laws
by \citet{dgcase-CockburnShu1989} and subsequently extended
to multidimensional systems of conservation laws by
\citet{dgcase-CockburnShu1998Systems}.
For time-dependent convection--diffusion systems,
\citet{dgcase-CockburnShu1998Diffusion} developed a local
DG formulation. In DG methods, the solution is approximated
by polynomial expansions within individual elements, with
inter-element coupling through numerical fluxes at element
faces. The element-local structure of the volume operations
and the compact communication pattern between neighbouring
elements provide opportunities for fine-grained parallelism
on modern GPU architectures. These properties are particularly
attractive for simulations involving multiple transported
scalars and spatially varying resolution. 

For urban dispersion problems, local mesh refinement allows
computational resources to be concentrated around buildings
and within the urban canopy, while coarser elements can be
employed in the surrounding flow. The combination of octree
meshes and immersed boundaries has previously been applied
to urban wind simulations involving complex building
geometries \citep{Mitkov2022}.
In explicit time integration, however, the smallest elements
can impose a restrictive global time step. Local time
stepping alleviates this restriction by allowing elements
at different refinement levels to advance at different
temporal resolutions
\citep{dgcase-GassnerHindenlangMunz2011LTS,
dgcase-ZanottiEtAl2015ComputFluids}.
The combination of spatial and temporal refinement requires
consistent treatment of numerical fluxes across non-conforming
interfaces to preserve local conservation
\citep{dgcase-ZanottiEtAl2015ComputFluids,Laughton2021}.
For passive-scalar dispersion, maintaining conservation
across these interfaces is particularly important when
evaluating cumulative scalar mass budgets over long
simulation periods.

An important question in turbulent scalar
dispersion concerns the extent to which the
statistical properties of a plume retain the
influence of its initial release conditions.
In spatially heterogeneous flows, scalar
released at different elevations can encounter
distinct distributions of mean shear, turbulent
transport and coherent flow structures before
reaching the same downstream region.

A finite urban canopy provides a setting in
which these effects can be examined across
successive regions of strongly heterogeneous
and recovering turbulent flow. Within the
canopy, flow separation, wake recirculation
and channeling introduce substantial spatial
variations in scalar transport. Beyond its
downstream edge, the plume continues to evolve
under the influence of the recovering flow
and the scalar distribution established within
the canopy.
The downstream evolution of a plume consequently
depends on both its accumulated transport history
and its subsequent spreading rates. In particular,
the convergence of plume statistics in one
spatial direction does not necessarily imply
a corresponding convergence in another.
Quantifying this directional dependence is
important for understanding how heterogeneous
turbulent flows redistribute the influence
of source conditions.

The present study investigates the persistence
of release-height effects on passive-scalar
dispersion through and beyond a finite urban
canopy using building-resolving large-eddy
simulations. Three questions are addressed.
First, how does the sensitivity of plume
geometry to release height evolve in the
lateral and vertical directions?
Second, how do differences in scalar transport
within the canopy and subsequent plume spreading
contribute to the downstream persistence of
release-height effects?
Third, how does the local flow environment
modify the response of scalar dispersion to
changes in release height and incident wind
direction?
These questions are examined using three
upstream and four internal releases in a
neutrally stratified 40-building neighborhood.
The analysis combines resolved scalar fluxes,
concentration-weighted spatial moments,
local spreading exponents and measures of
inter-source variability.

\section{Numerical methodology and case design}
\label{sec:methodology}

\subsection{Filtered flow and scalar equations}
\label{sec:les_model}

The neutrally stratified urban flow is simulated using
large-eddy simulation (LES) with a weakly compressible
isothermal formulation. Pollutants are treated as passive
scalars without feedback on the flow field. Buoyancy,
chemical reactions and deposition are neglected.

We write the filtered equations for mass, momentum and passive-scalar
transport in conservative form over the full computational domain,
\begin{gather}
    \frac{\partial\mathbf U}{\partial t}
    +\sum_{j=1}^{3}\frac{\partial\mathbf F_j}{\partial x_j}
    =\mathbf S ,
    \label{eq:conservative_system}
\\
    \mathbf U=\begin{pmatrix}\rho\\ \rho u_i\\ C_k\end{pmatrix},\qquad \mathbf S=\begin{pmatrix}0\\ I_i\\ s_k\end{pmatrix},\notag\\
    \mathbf F_j=\begin{pmatrix}
        \rho u_j\\
        \rho u_i u_j+p\delta_{ij}-\sigma_{ij}^{\mathrm{mol}}-\sigma_{ij}^{\mathrm{sgs}}\\
        u_j C_k+j_{j,k}
    \end{pmatrix}.
    \label{eq:conservative_flux_source}
\end{gather}
Here $\rho$, $u_i$ and $p$ denote the resolved density, velocity and
pressure. The momentum block has one entry for each direction
$i=1,2,3$, with source $I_i$. The scalar block has one entry for each
pollutant release $k$, with mass concentration $C_k$, volumetric mass
source $s_k$ and diffusive flux $j_{j,k}$ in direction $x_j$.
The filtering notation is omitted for brevity. The pressure is related
to the density through the isothermal equation of state,
\begin{equation}
    p=c_s^2\rho,
    \label{eq:equation_of_state}
\end{equation}
where, $c_s=24\,\mathrm{m\,s^{-1}}$ is the numerical sound speed
used in the reference neighbourhood simulation. With
$U_{\mathrm{ref}}=2\,\mathrm{m\,s^{-1}}$, the reference Mach
number is $Ma_{\mathrm{ref}}=U_{\mathrm{ref}}/c_s=0.0833$.
The formulation therefore operates in the low-Mach-number
regime while retaining a conservative density-based
description of the flow.

The molecular viscous stress is expressed as
\begin{equation}
    \sigma_{ij}^{\mathrm{mol}}
    =2\rho\nu
    \left(
        S_{ij}-\frac{1}{3}S_{kk}\delta_{ij}
    \right),
    \label{eq:molecular_stress}
\end{equation}
where $\nu$ is the molecular kinematic viscosity,
$\delta_{ij}$ is the Kronecker delta and $S_{ij}$
is the resolved strain-rate tensor,
\begin{equation}
    S_{ij}=
    \frac{1}{2}
    \left(
        \frac{\partial u_i}{\partial x_j}
        +\frac{\partial u_j}{\partial x_i}
    \right).
    \label{eq:strain_tensor}
\end{equation}
The unresolved momentum transport is represented using
the wall-adapting local eddy-viscosity (WALE) model
\citep{NicoudDucros1999}. The modelled subgrid-scale
(SGS) stress contribution is
\begin{equation}
    \sigma_{ij}^{\mathrm{sgs}}
    =2\rho\nu_{\mathrm{sgs}}
    \left(
        S_{ij}-\frac{1}{3}S_{kk}\delta_{ij}
    \right).
    \label{eq:sgs_stress}
\end{equation}
The SGS kinematic viscosity is calculated as
\begin{equation}
    \nu_{\mathrm{sgs}}
    =(C_w\Delta)^2
    \frac{
        (S_{ij}^{d}S_{ij}^{d})^{3/2}
    }{
        (S_{ij}S_{ij})^{5/2}
        +(S_{ij}^{d}S_{ij}^{d})^{5/4}
    },
    \label{eq:wale_viscosity}
\end{equation}
where $C_w$ is the WALE model coefficient and
$\Delta$ is the local LES filter width.
The traceless symmetric part of the squared
velocity-gradient tensor is defined as
\begin{equation}
    S_{ij}^{d}
    =
    \frac{1}{2}
    \left(
        g_{ik}g_{kj}+g_{jk}g_{ki}
    \right)
    -\frac{1}{3}\delta_{ij}g_{kl}g_{lk},
    \label{eq:wale_tensor}
\end{equation}
with
\begin{equation}
    g_{ij}=\frac{\partial u_i}{\partial x_j}.
    \label{eq:velocity_gradient}
\end{equation}
The WALE closure accounts for both strain and
rotation through the local velocity-gradient tensor
and provides the near-wall behaviour of the SGS
viscosity without an explicit wall-damping function.

For pollutant release configuration $k$, the conserved
scalar variable is the mass concentration,

\begin{equation}
    C_k=\rho Y_k,
    \label{eq:mass_concentration}
\end{equation}
where $Y_k$ is the scalar mass fraction. The diffusive flux in
\eqref{eq:conservative_flux_source} includes molecular and SGS diffusion and is
modelled as

\begin{equation}
    j_{j,k}
    =-\rho
    \left(
        D_m+\frac{\nu_{\mathrm{sgs}}}
        {Sc_{\mathrm{sgs}}}
    \right)
    \frac{\partial Y_k}{\partial x_j},
    \label{eq:scalar_diffusive_flux}
\end{equation}
where $D_m$ is the molecular scalar diffusivity and
$Sc_{\mathrm{sgs}}$ is the SGS Schmidt number.

The corresponding effective scalar diffusivity is

\begin{equation}
    D_{\mathrm{eff}}
    =D_m+\frac{\nu_{\mathrm{sgs}}}{Sc_{\mathrm{sgs}}}.
    \label{eq:effective_diffusivity}
\end{equation}
Each passive scalar is advanced using the same
carrier-flow formulation but with independent source
and concentration fields. The scalar equations are
coupled to the flow through the resolved velocity,
density and SGS viscosity, while the momentum equations
remain independent of the scalar concentrations.

\subsection{Immersed boundaries, discontinuous Galerkin discretisation and local time stepping}
\label{sec:numerical_algorithm}

The flow and passive-scalar equations are solved on a static Cartesian
octree mesh. The zero level set of a signed distance function (SDF)
represents the ground and building surfaces. Its sign at each solution
point defines the mask $\chi$, which is one in the solid and zero in
the fluid. The momentum source $I_i$ in \eqref{eq:conservative_flux_source} is the
$i$th component of the immersed-boundary force per unit volume.
The volume-penalisation immersed boundary method (IBM) of \citet{dgcase-Kou2022} gives

\begin{equation}
    I_i = \frac{\chi\rho}{\eta_{\mathrm p}}\,(u_{s,i}-u_i).
    \label{eq:ibm_source}
\end{equation}
Here $u_{s,i}$ is the prescribed solid velocity component and
$\eta_{\mathrm p}>0$ is the penalisation time scale. In the fluid,
$\chi=0$ and $I_i=0$. In the stationary ground and buildings,
$\chi=1$ and $u_{s,i}=0$, giving $I_i=-\rho u_i/\eta_{\mathrm p}$.
This force damps the velocity towards zero. For each passive scalar,
a zero normal flux is imposed at the wall.

In each hexahedral element $\Omega^e$, four Gauss--Lobatto--Legendre
nodes per direction define a tensor-product Lagrange interpolant of
degree $K=3$ on $4^3=64$ nodes. The strong-form DG discretisation of
\eqref{eq:conservative_system} differentiates the element interpolant of
the flux $\mathbf F$. On each face, $\mathbf F_n^-$ is
the normal flux evaluated from inside $\Omega^e$, and
$\widehat{\mathbf F}_n$ is the numerical flux shared by the two
elements, with its advective part computed from the two face states
\citep{dgcase-Toro2009}. Both are oriented along the outward normal of $\Omega^e$.

Time integration follows the local time-stepping DG (LTS-DG)
predictor--corrector framework of
\citet{dgcase-GassnerDumbserHindenlangMunz2011JCP,dgcase-GassnerHindenlangMunz2011LTS}.
Each element selects a step $\Delta t_n^e=t_{n+1}^e-t_n^e$ satisfying its local
stability constraint and predicts its state over that step. The
corrector uses the predictions on either side of each face to compute
a common numerical flux \citep{dgcase-ZanottiEtAl2015ComputFluids}.
The local predictor can be constructed using a Cauchy--Kowalevski (CK)
expansion or a continuous explicit Runge--Kutta (CERK) method
\citep{dgcase-DumbserEtAl2008JCP,dgcase-OwrenZennaro1992}. We use the MSCERK(2,2)
predictor of \citet{dgcase-LiuZhangQin2026} to obtain the continuous prediction
$\mathcal P^e(t)$ in element $e$.

\begin{figure}[!htbp]\singlespacing\small
    \centering
    \includegraphics[width=.88\linewidth]{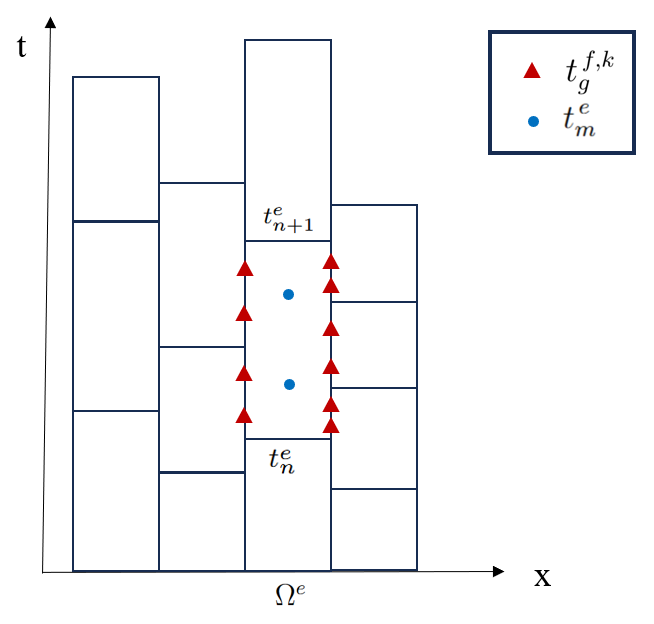}
    \caption{Time quadrature in one-dimensional local time stepping. Blue circles mark the element quadrature times and red triangles the face quadrature times.}
    \label{fig:lts_quadrature}
\end{figure}

In the corrector we integrate the interior and common fluxes separately
in time, following equation~(3.34) of \citet{dgcase-LiuZhangLuanLiu2026}.
Let $\hat U^{e,n}$ collect the nodal values of $\mathbf U$ in element
$e$ at time $t_n^e$. The update is

\begin{equation}
\begin{aligned}
&\hat U^{e,n+1}
\approx
\hat U^{e,n}\\
&\quad +
\sum_{m=1}^{N_{\mathrm{vol}}^e}
\omega_m^{\,e}\,
\left[
\mathcal L^e\bigl(\mathcal P^e(t_m^{\,e})\bigr)
+
\sum_{f\subset\partial\Omega^e}
\mathcal C_{f,\mathrm{int}}^e\bigl(\mathcal P^{e,-}(t_m^{\,e})\bigr)
\right]
\\
&\quad
+
\sum_{f\subset\partial\Omega^e}
\sum_{k=1}^{N_{\mathrm{sub}}^f}
\sum_{g=1}^{N_t^{f,k}}
w_g^{\,f,k}\,
\mathcal C_{f,\mathrm{cf}}^e\bigl(\mathcal P^{e,-}(t_g^{\,f,k}),\mathcal P^{e,+}(t_g^{\,f,k})\bigr).
\end{aligned}
\label{eq:dg_split_update}
\end{equation}
Figure~\ref{fig:lts_quadrature} shows the two sets of quadrature
times. Over the local step $[t_n^e,t_{n+1}^e]$, the volume term
$\mathcal L^e$ and the interior face term $\mathcal C_{f,\mathrm{int}}^e$
use the same times $t_m^e$ and weights $\omega_m^e$. Their interior
flux contributions thus cancel in the element balance at each $t_m^e$.
On face $f$, the step endpoints on either side determine the time
subintervals. In subinterval $k$, the common-flux term
$\mathcal C_{f,\mathrm{cf}}^e$ uses both traces $\mathcal P^{e,-}$
and $\mathcal P^{e,+}$ at times $t_g^{f,k}$ with weights $w_g^{f,k}$.
The resulting flux integral enters the two element balances with
opposite signs. At non-conforming interfaces, the coarse face is partitioned into shared subfaces corresponding to the adjacent finer elements. The numerical flux is evaluated consistently on each subface and accumulated in the corresponding element residuals, with opposite orientations on the two sides, thereby maintaining conservative flux exchange across refinement levels.

MSCERK(2,2) uses two stored time levels and evaluates two new stages
per step. Each stage requires only the nodal volume term
$\mathcal L^e=\mathbf S-\nabla\cdot\mathbf F$ within the element.
The stage values and the continuous predictor are

\begin{equation}
  \begin{aligned}
    Y_0 &= \hat U^{e,n-1}, \quad Y_1 = \hat U^{e,n},\\
    Y_2 &= Y_1 + \Delta t_n^e\big[a_1\mathcal L^e(Y_0)+a_2\mathcal L^e(Y_1)\big],\\
    \mathcal P^e(t_n^e+\theta\,\Delta t_n^e)
        &= Y_1+\Delta t_n^e\sum_{r=0}^2 b_r(\theta)\,\mathcal L^e(Y_r),
        \, 0\leq\theta\leq1 .
  \end{aligned}
  \label{eq:mscerk22_predictor}
\end{equation}
The residual at $Y_0$ is retained from the previous step. Only those
at $Y_1$ and $Y_2$ are evaluated in the current step. Let
$\alpha=\Delta t_n^e/\Delta t_{n-1}^e$ be the ratio of the current to the previous
step length in the same element, and set $d=\sqrt{2}+2\alpha$.
Equation~(11) of \citet{dgcase-LiuZhangQin2026} then gives

\begin{equation}
  \begin{aligned}
    a_1 &= -\alpha, \qquad a_2 = \sqrt{2}+\alpha,\\
    b_0(\theta) &= -\frac{\alpha^2}{d}\,\theta^2
                   +\frac{\sqrt{2}\,\alpha^2}{3d}\,\theta^3,\\
    b_1(\theta) &= \theta+\frac{2\alpha^2-1}{2d}\,\theta^2
                   -\frac{\alpha(1+\sqrt{2}\,\alpha)}{3d}\,\theta^3,\\
    b_2(\theta) &= \frac{1}{2d}\,\theta^2
                   +\frac{\alpha}{3d}\,\theta^3 .
  \end{aligned}
  \label{eq:mscerk22_coefficients}
\end{equation}
For consecutive steps of equal length, $\alpha=1$.
These weights give a third-order continuous predictor for evaluating
the interface traces at the time quadrature points. Wall-clock timings for the neighbourhood simulations are reported
in \ref{sec:computational_efficiency}.

\subsection{Street-level wind speeds in AIJ Case C}
\label{sec:aij_case_c}

\begin{figure}[tp]\singlespacing\small
    \centering
    \includegraphics[width=\linewidth,trim=0 14bp 0 4bp,clip]{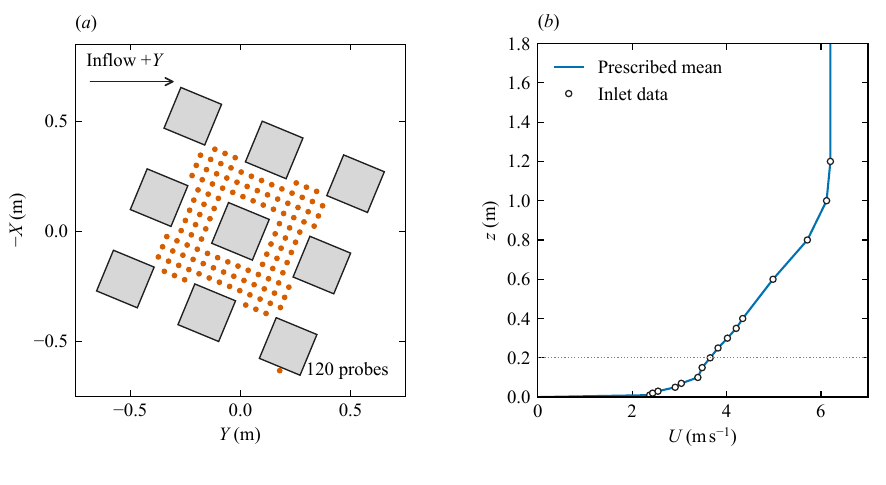}
    \caption{AIJ Case C. (\textit{a}) Building footprints, wind direction and 120 probe locations. (\textit{b}) Prescribed mean inlet profile. Circles mark the input data and the dotted line marks $z=D$.}
    \label{fig:aij_case_c_inlet}
\end{figure}

We compared the predicted wind speeds with wind-tunnel measurements from
Case C of the Architectural Institute of Japan (AIJ)
\citep{Nonomura2003,dgcase-NonomuraEtAl2025CaseC,dgcase-KikumotoEtAl2026}.
Eight cubes of side $D=0.20\,\mathrm{m}$ surround a building of height $2D$,
with streets of width $D$ between them. The wind approaches at
$22.5^\circ$ to the array axis (figure~\ref{fig:aij_case_c_inlet}\textit{a}).
The mean approach speed is $2.434\,\mathrm{m\,s^{-1}}$ at the probe height
($z=0.1D$) and $U_D=3.654\,\mathrm{m\,s^{-1}}$ at roof height ($z=D$),
giving $Re_D=U_D D/\nu=52\,000$ (figure~\ref{fig:aij_case_c_inlet}\textit{b}).

\begin{figure*}[tp]\singlespacing\small
    \centering
    \setlength{\unitlength}{0.01\linewidth}
    \begin{picture}(100,31)
        \put(0,28){\makebox(0,0)[bl]{(\textit{a})}}
        \put(25.1,28){\makebox(0,0)[bl]{(\textit{b})}}
        \put(51.2,28){\makebox(0,0)[bl]{(\textit{c})}}
        \put(76.3,28){\makebox(0,0)[bl]{(\textit{d})}}
        \put(0,3.7){\includegraphics[viewport=38.15 34.58 198.16 194.60,clip,width=23.7\unitlength]{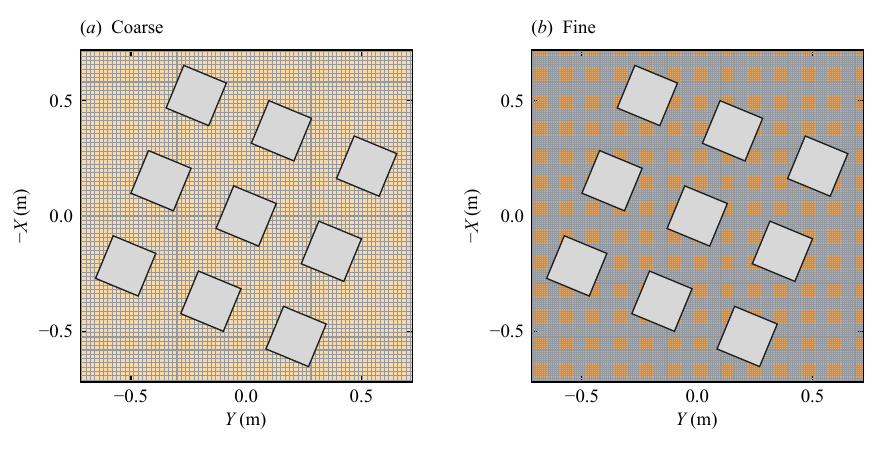}}
        \put(25.1,3.7){\includegraphics[viewport=254.67 34.58 414.68 194.60,clip,width=23.7\unitlength]{figures/aij_case_c_mesh_plan.pdf}}
        \put(51.2,3.7){\includegraphics[viewport=42.65 38.95 198.30 194.60,clip,width=23.7\unitlength]{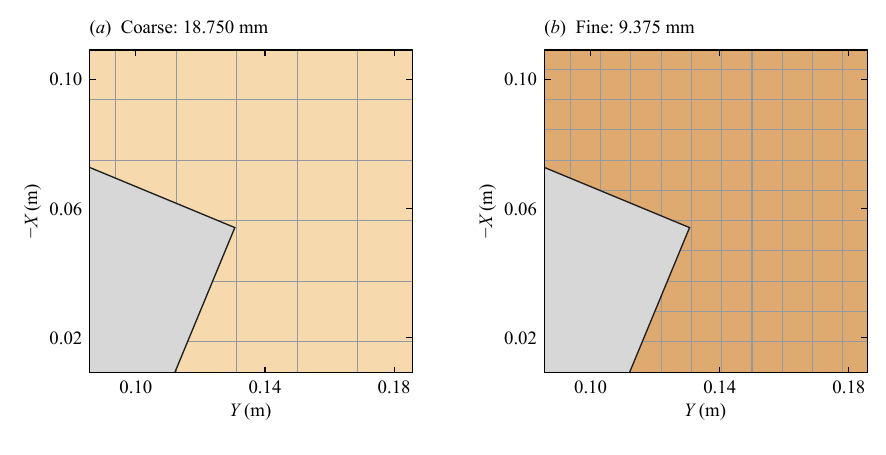}}
        \put(76.3,3.7){\includegraphics[viewport=260.92 38.95 416.57 194.60,clip,width=23.7\unitlength]{figures/aij_case_c_mesh_corner.pdf}}
        {\color[rgb]{0.65,0.1,0.13}\linethickness{0.7pt}
         \put(13.25,15.69){\framebox(1.64,1.64){}}
         \put(38.35,15.69){\framebox(1.64,1.64){}}}
        \linethickness{0.8pt}
        \put(16,1.1){\line(1,0){8.19}}
        \put(25.3,1.1){\makebox(0,0)[l]{$0.5\,\mathrm{m}$}}
        \put(67,1.1){\line(1,0){4.72}}
        \put(73,1.1){\makebox(0,0)[l]{$20\,\mathrm{mm}$}}
    \end{picture}
    \caption{Horizontal mesh at $z=0.1D$. (\textit{a},\textit{b}) Coarse and fine meshes across the array. The outlined squares mark the $100\,\mathrm{mm}\times100\,\mathrm{mm}$ area enlarged in (\textit{c},\textit{d}), where the cell widths are $18.75$ and $9.375\,\mathrm{mm}$, respectively.}
    \label{fig:aij_case_c_mesh_plan}
\end{figure*}

\begin{figure*}[tp]\singlespacing\small
    \centering
    \hbox to \linewidth{\hfil\vbox{\offinterlineskip
        \hbox{\includegraphics[width=.85\linewidth,trim=0 208bp 0 14bp,clip]{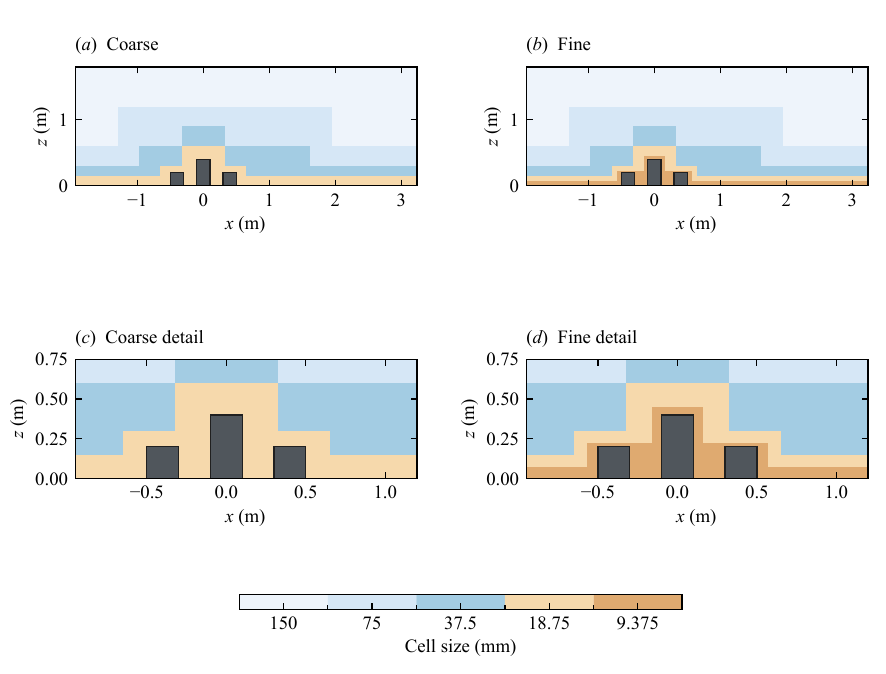}}
        \kern4pt
        \hbox{\includegraphics[width=.85\linewidth,trim=0 68bp 0 155bp,clip]{figures/aij_case_c_mesh.pdf}}
        \kern3pt
        \hbox{\includegraphics[width=.85\linewidth,trim=0 5bp 0 280bp,clip]{figures/aij_case_c_mesh.pdf}}}\hfil}
    \caption{Cell widths (mm) along the central row of buildings. Left, coarse mesh. Right, fine mesh. (\textit{a},\textit{b}) Full height. (\textit{c},\textit{d}) Building detail.}
    \label{fig:aij_case_c_mesh}
\end{figure*}

The computational domain was $4.8\,\mathrm{m}$ long, $3.0\,\mathrm{m}$ wide and
$1.8\,\mathrm{m}$ high. The coarse and fine octree meshes contained
$460\,608$ and $1\,813\,568$ cells, respectively. Figures~\ref{fig:aij_case_c_mesh_plan}
and~\ref{fig:aij_case_c_mesh} show the meshes at probe height and along the central
row of buildings. At the central building the cell widths were $18.75$ and
$9.375\,\mathrm{mm}$ (figure~\ref{fig:aij_case_c_mesh_plan}\textit{c},\textit{d}).
Both simulations used the same fluctuating inflow and averaging interval
($4\leq t\leq 14\,\mathrm{s}$).

\begin{figure}[tp]\singlespacing\small
    \centering
    \hbox to \linewidth{\hfil\vbox{\offinterlineskip
        \hbox{\includegraphics[width=.93\linewidth,trim=0 409bp 0 4bp,clip]{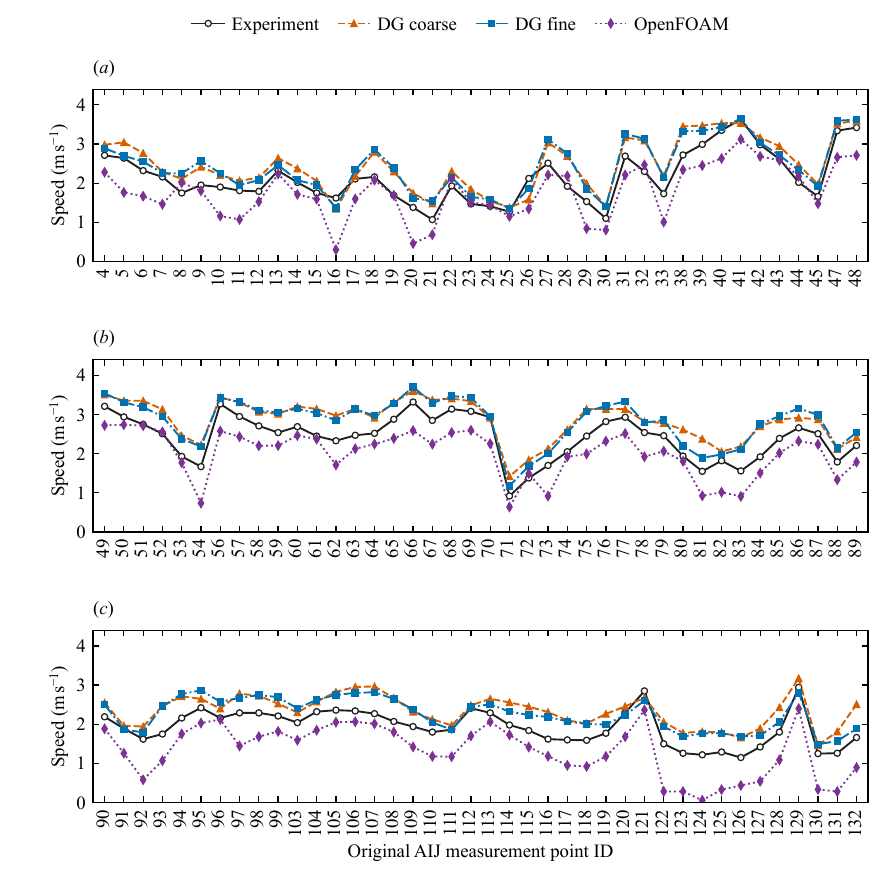}}
        \kern2pt
        \hbox{\includegraphics[width=.93\linewidth,trim=0 288bp 0 26bp,clip]{figures/aij_case_c_points.pdf}}
        \kern4pt
        \hbox{\includegraphics[width=.93\linewidth,trim=0 158bp 0 156bp,clip]{figures/aij_case_c_points.pdf}}
        \kern4pt
        \hbox{\includegraphics[width=.93\linewidth,trim=0 10bp 0 286bp,clip]{figures/aij_case_c_points.pdf}}}\hfil}
    \caption{Mean wind speeds at the 120 probes in order of their experimental identifiers. Each panel shows 40 probes. The wind-tunnel and DG results give $\overline{|\mathbf u|}$, and the steady OpenFOAM results give $|\overline{\mathbf u}|$ \citep{dgcase-Eddy3DCaseC2026}.}
    \label{fig:aij_case_c_points}
\end{figure}

Wind speeds at the 120 probes are compared in figure~\ref{fig:aij_case_c_points}
and the corresponding statistics are given in table~\ref{tab:aij_case_c_stats}.

\begingroup

\begin{table}[!htbp]
\centering
\singlespacing
\small
\caption{Comparison of predicted wind speeds with
the AIJ Case C wind-tunnel measurements at 120
equally weighted probe locations. The measured mean
wind speed is $2.163\,\mathrm{m\,s^{-1}}$.
Bias is defined as the predicted minus the measured
wind speed.}
\label{tab:aij_case_c_stats}
\medskip
\setlength{\tabcolsep}{3pt}
\renewcommand{\arraystretch}{1.12}
\resizebox{\linewidth}{!}{%
\begin{tabular}{lrrr}
\toprule
Statistic & Coarse DG & Fine DG & OpenFOAM \\
\midrule
Mean speed ($\mathrm{m\,s^{-1}}$)
    & 2.557 & 2.506 & 1.700 \\
Mean bias ($\mathrm{m\,s^{-1}}$)
    & $+0.394$ & $+0.343$ & $-0.463$ \\
MAE ($\mathrm{m\,s^{-1}}$)
    & 0.412 & 0.359 & 0.485 \\
RMSE ($\mathrm{m\,s^{-1}}$)
    & 0.452 & 0.404 & 0.559 \\
MAPE (\%)
    & 21.22 & 18.10 & 25.16 \\
Pearson's $r$
    & 0.928 & 0.937 & 0.894 \\
Within $\pm25\%$ ($n$)
    & 74 & 95 & 76 \\
FAC2 (\%)
    & 100.0 & 100.0 & 90.0 \\
\bottomrule
\end{tabular}%
}
\end{table}

\subsection{Neighbourhood geometry and release configurations}
\label{sec:neighbourhood}

The neighbourhood comprises 40 rectangular buildings of
different heights and plan dimensions
(figure~\ref{fig:neighbourhood}). The building array extends
approximately $558\,\mathrm{m}$ in the $x$ direction and
$342\,\mathrm{m}$ in the $y$ direction. The tallest building is
$54\,\mathrm{m}$ high. The computational domain measures
$1280\,\mathrm{m}\times512\,\mathrm{m}\times256\,\mathrm{m}$.
The coordinates are fixed to the building geometry, with $x$
aligned with the reference approach flow, $y$ horizontal and
perpendicular to $x$, and $z$ measured vertically from the ground.

\begin{figure*}[tbp]\singlespacing\small
    \centering
    \includegraphics[width=0.95\linewidth,height=0.76\textheight,keepaspectratio]
    {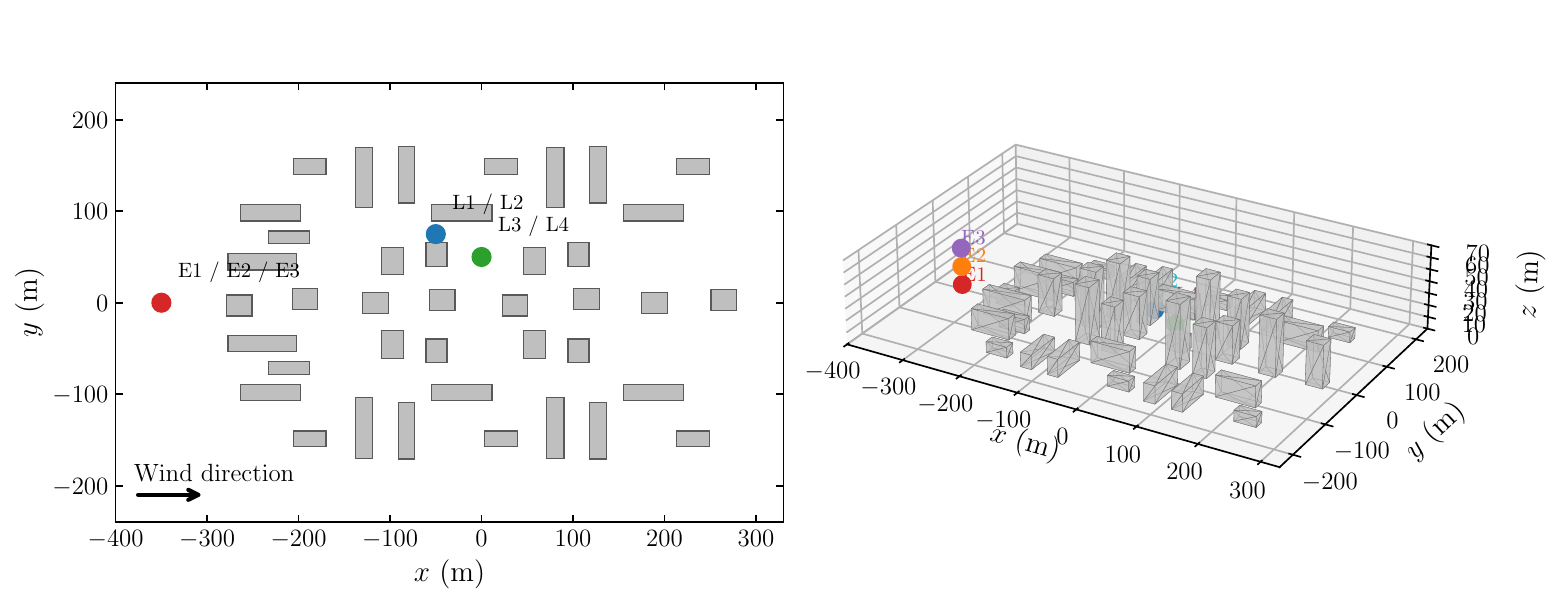}
    \caption{Plan view and three-dimensional geometry of the
    neighbourhood, showing the positions of the three upstream
    releases (E1--E3) and four releases within the building array
    (L1--L4).}
    \label{fig:neighbourhood}
\end{figure*}

The reference height is $H_{\mathrm{ref}}=19.571\,\mathrm{m}$.
The reference approach speed is
$U_{\mathrm{ref}}=2\,\mathrm{m\,s^{-1}}$ at
$z_{\mathrm{ref}}=24\,\mathrm{m}$. The reference Reynolds number is

\begin{equation}
    Re_H=\frac{U_{\mathrm{ref}}H_{\mathrm{ref}}}{\nu}
    \approx 2.60\times10^6.
    \label{eq:reynolds_number}
\end{equation}
For the reference approach direction, a vertically varying
neutral inlet profile drives the flow. A pressure condition is
applied at the downstream boundary, and slip conditions are
applied at the lateral boundaries. The production octree mesh is locally refined around the building array.
Its leaf cells have side lengths of 4, 8, 16 and 32\,m.
The mesh contains 779\,264 leaf cells and 49\,872\,896 solution points
(\ref{app:grid_sensitivity}). The
simulation parameters are listed in table~\ref{tab:case_parameters}.

The three upstream sources E1--E3 share the horizontal position
$(x_s,y_s)=(-350,0)\,\mathrm{m}$ and have release heights
$z_s/H_{\mathrm{ref}}=0.2$, 1.0 and 1.8, respectively.
The two pairs of internal sources are located at
$(x_s,y_s)=(-50,75)\,\mathrm{m}$ in a street region (L1 and L2)
and $(x_s,y_s)=(0,50)\,\mathrm{m}$ in a building wake
(L3 and L4). At each internal location, the lower and upper
sources are placed at $z_s/H_{\mathrm{ref}}=0.2$ and 1.0,
respectively. Each source supplies its own passive scalar
through a volumetric release at a mass rate of
$\dot{m}_k=10^{-4}\,\mathrm{kg\,s^{-1}}$.

The reference simulations extend to $t=9600\,\mathrm{s}$.
Scalar statistics are accumulated over the interval from
$1200$ to $9600\,\mathrm{s}$, giving an averaging duration of
$8400\,\mathrm{s}$. Horizontal sections at
$z/H_{\mathrm{ref}}=0.2$, 1.0 and 1.8 are used to examine the
concentration field and scalar fluxes. Cross-stream planes
are used to track plume development. The sensitivity of the
E2 plume to the reference wind speed at fixed wind direction
is examined in \ref{sec:wind_speed_similarity}.

\begin{table*}[!t]
\centering
\singlespacing
\small
\caption{Geometric, physical and numerical parameters
of the reference large-eddy simulations at
$U_{\mathrm{ref}}=2\,\mathrm{m\,s^{-1}}$.
The reference wind speed is prescribed at
$z_{\mathrm{ref}}=24\,\mathrm{m}$ above the ground.
The dimensionless averaging time is defined as
$T_{\mathrm{avg}}^*=T_{\mathrm{avg}}U_{\mathrm{ref}}/
H_{\mathrm{ref}}$.}
\label{tab:case_parameters}
\medskip
\setlength{\tabcolsep}{3.2pt}
\renewcommand{\arraystretch}{1.12}
\resizebox{\linewidth}{!}{%
\begin{tabular}{lcc@{\hspace{1.8em}}lcc}
\toprule
Parameter & Symbol & Value &
Parameter & Symbol & Value \\
\midrule

\multicolumn{3}{l}{\textit{Urban geometry}} &
\multicolumn{3}{l}{\textit{Numerical discretization}} \\
\cmidrule(r){1-3}\cmidrule(l){4-6}

Number of buildings
    & $N_b$ & 40 &
DG polynomial degree
    & $K$ & 3 \\

Array dimensions (m)
    & $L_{b,x}\times L_{b,y}$ & $558\times342$ &
Cell sizes (m)
    & $\Delta$ & 4, 8, 16, 32 \\

Maximum building height (m)
    & $H_{\max}$ & 54 &
Solution points per cell
    & $N_{\mathrm{sp}}$ & 64 \\

Mean building height (m)
    & $\overline{H}$ & -- &
Number of leaf cells
    & $N_c$ & 779\,264 \\

Standard deviation of building heights (m)
    & $\sigma_H$ & -- &
Total number of solution points
    & $N_p$ & 49\,872\,896 \\

Plan area density
    & $\lambda_p$ & -- &
CFL number
    & $\mathrm{CFL}$ & 0.38 \\

Frontal area density ($0^{\circ}$)
    & $\lambda_f$ & -- &
WALE model coefficient
    & $C_w$ & 0.5 \\

Domain length (m)
    & $L_x$ & 1280 &
SGS Schmidt number
    & $Sc_{\mathrm{sgs}}$ & 0.7 \\

Domain width (m)
    & $L_y$ & 512 &
Numerical sound speed ($\mathrm{m\,s^{-1}}$)
    & $c_s$ & 24 \\

Domain height (m)
    & $L_z$ & 256 &
Reference Mach number
    & $Ma_{\mathrm{ref}}$ & 0.0833 \\

\addlinespace[5pt]

\multicolumn{3}{l}{\textit{Physical parameters}} &
\multicolumn{3}{l}{\textit{Scalar release and statistics}} \\
\cmidrule(r){1-3}\cmidrule(l){4-6}

Reference building height (m)
    & $H_{\mathrm{ref}}$ & 19.571 &
Total number of release sources
    & $N_s$ & 7 \\

Reference wind speed ($\mathrm{m\,s^{-1}}$)
    & $U_{\mathrm{ref}}$ & 2.0 &
Source side length (m)
    & $\ell_s$ & 1.577 \\

Reference height for inlet velocity (m)
    & $z_{\mathrm{ref}}$ & 24 &
Emission rate per source ($\mathrm{kg\,s^{-1}}$)
    & $\dot{m}_k$ & $10^{-4}$ \\

Reference air density ($\mathrm{kg\,m^{-3}}$)
    & $\rho_0$ & 1.204 &
Total simulation time (s)
    & $T$ & 9600 \\

Kinematic viscosity ($\mathrm{m^2\,s^{-1}}$)
    & $\nu$ & $1.506\times10^{-5}$ &
Spin-up time (s)
    & $T_{\mathrm{spin}}$ & 1200 \\

Molecular scalar diffusivity ($\mathrm{m^2\,s^{-1}}$)
    & $D_m$ & $1.5\times10^{-5}$ &
Averaging time (s)
    & $T_{\mathrm{avg}}$ & 8400 \\

Reference Reynolds number
    & $Re_H$ & $2.60\times10^6$ &
Sampling interval (s)
    & $\Delta t_s$ & 5 \\

Molecular Schmidt number
    & $Sc$ & 1.004 &
Number of statistical samples
    & $N_{\mathrm{samples}}$ & 1680 \\

    & & &
Averaging block duration (s)
    & $T_{\mathrm{block}}$ & 300 \\

    & & &
Dimensionless averaging time
    & $T_{\mathrm{avg}}^*$ & 858.4 \\

\bottomrule
\end{tabular}%
}
\end{table*}

\subsection{Scalar budgets and statistical convergence}
\label{sec:scalar_budgets}

The global scalar mass balance is evaluated to assess
the conservation properties of the numerical method
in the presence of immersed boundaries, non-conforming
mesh interfaces and local time stepping. For each
passive scalar $k$, the instantaneous mass retained
within the computational domain is defined as

\begin{equation}
    M_k(t)=\int_{\Omega_f} C_k(\boldsymbol{x},t)
    \,\mathrm{d}V,
    \label{eq:scalar_mass}
\end{equation}
where $C_k$ is the scalar mass concentration and
$\Omega_f$ denotes the fluid region of the
computational domain.

For a constant volumetric emission rate $\dot{m}_k$,
the cumulative scalar mass balance is expressed as

\begin{equation}
    M_k(t)-M_k(0)
    +M_{k,\mathrm{out}}(t)
    -M_{k,\mathrm{in}}(t)
    =\dot{m}_k t,
    \label{eq:scalar_mass_balance}
\end{equation}
where $M_{k,\mathrm{out}}$ and $M_{k,\mathrm{in}}$
denote the cumulative scalar masses transported
out of and into the computational domain,
respectively. The relative mass conservation
residual is defined as
\begin{equation}
    \varepsilon_{M,k}(t)=
    \frac{
        M_k(t)-M_k(0)
        +M_{k,\mathrm{out}}(t)
        -M_{k,\mathrm{in}}(t)
        -\dot{m}_k t
    }{\dot{m}_k t}.
    \label{eq:mass_residual}
\end{equation}
The boundary transport and volumetric source
contributions are accumulated during the numerical
integration, independently of the scalar mass
retained within the domain. The global mass-balance diagnostic is applied to E1 using the
recorded source input and boundary transport.

The fraction of the emitted scalar mass remaining
within the computational domain is additionally
quantified by

\begin{equation}
    f_{M,k}(t)=
    \frac{M_k(t)}{\dot{m}_k t},
    \label{eq:mass_retention}
\end{equation}
providing a global measure of scalar retention
for the different release configurations.

For the reference wind-speed cases
($U_{\mathrm{ref}}=2\,\mathrm{m\,s^{-1}}$),
scalar statistics are accumulated from 1200 to 9600\,s.
The temporal mean and variance of the
scalar concentration are defined as

\begin{align}
    \overline{C}_k
    &=
    \frac{1}{T_a}
    \int_{t_0}^{t_0+T_a}
    C_k(t)\,\mathrm{d}t,
    \label{eq:mean_concentration}
    \\
    \sigma_{C,k}^{2}
    &=
    \overline{C_k^2}
    -\overline{C}_k^{\,2},
    \label{eq:concentration_variance}
\end{align}
where $t_0=1200\,\mathrm{s}$ and
$T_a=8400\,\mathrm{s}$.

The statistical convergence of the mean
concentration is assessed using consecutive
averaging blocks of 300\,s. The cumulative mean
obtained from the first $n$ blocks is compared
with the mean over the complete averaging
interval using the relative $L_2$ difference,

\begin{equation}
    \varepsilon_{L_2,k}^{(n)}
    =
    \frac{
        \left\|
        \overline{C}_k^{(n)}
        -\overline{C}_k^{(N)}
        \right\|_2
    }{
        \left\|
        \overline{C}_k^{(N)}
        \right\|_2
    },
    \label{eq:statistical_convergence}
\end{equation}
where $N=28$ is the total number of averaging
blocks. The difference between the concentration
fields averaged over the first and second halves
of the sampling interval is also examined to
provide a complementary assessment of statistical
convergence without overlapping averaging periods.


\subsection{Dispersion metrics}
\label{sec:dispersion_metrics}

The dispersion metrics quantify plume dilution, lateral and
vertical spreading, and scalar redistribution within and beyond
the neighbourhood. Cross-sectional metrics are evaluated for
both upstream and internal releases using the time-averaged
concentration fields.

The scalar concentration is normalised using the
reference velocity, reference height and mass emission
rate as

\begin{equation}
    C_k^* =
    \frac{C_k U_{\mathrm{ref}}H_{\mathrm{ref}}^2}
    {\dot{m}_k}.
    \label{eq:concentration_scaling}
\end{equation}
The corresponding dimensionless streamwise distance
from the release location is defined as

\begin{equation}
    \xi=\frac{x-x_s}{H_{\mathrm{ref}}}.
    \label{eq:streamwise_distance}
\end{equation}

\subsubsection{Plume dilution and spatial development}

The maximum mean concentration in each cross-stream
plane is defined as

\begin{equation}
    C_{\max,k}^*(x)
    =
    \max_{(y,z)\in A_f(x)}
    \overline{C}_k^*(x,y,z),
    \label{eq:maximum_concentration}
\end{equation}
where $A_f(x)$ denotes the fluid portion of the
cross-stream plane at streamwise position $x$.
The downstream evolution of $C_{\max,k}^*$ provides
a measure of plume dilution.

The dimensionless cross-sectionally integrated
concentration is defined as

\begin{equation}
    I_{C,k}^*(x)
    =
    \frac{U_{\mathrm{ref}}}{\dot{m}_k}
    \int_{A_f(x)}
    \overline{C}_k\,\mathrm{d}A.
    \label{eq:integrated_concentration}
\end{equation}
Unlike the streamwise scalar mass flux,
$I_{C,k}^*$ is not a conserved quantity and is
influenced by the local velocity distribution
and scalar accumulation.

The concentration-weighted plume centroids in the
lateral and vertical directions are calculated as

\begin{equation}
    y_{c,k}(x)=
    \frac{
        \int_{A_f(x)} y\overline{C}_k\,\mathrm{d}A
    }{
        \int_{A_f(x)} \overline{C}_k\,\mathrm{d}A
    },
    \label{eq:lateral_centroid}
\end{equation}
\begin{equation}
    z_{c,k}(x)=
    \frac{
        \int_{A_f(x)} z\overline{C}_k\,\mathrm{d}A
    }{
        \int_{A_f(x)} \overline{C}_k\,\mathrm{d}A
    }.
    \label{eq:vertical_centroid}
\end{equation}

The lateral and vertical dispersion widths are
obtained from the second central moments of the
mean concentration distribution:

\begin{equation}
    \sigma_{y,k}^2(x)=
    \frac{
        \int_{A_f(x)}
        (y-y_{c,k})^2\overline{C}_k\,\mathrm{d}A
    }{
        \int_{A_f(x)}\overline{C}_k\,\mathrm{d}A
    },
    \label{eq:lateral_width}
\end{equation}
\begin{equation}
    \sigma_{z,k}^2(x)=
    \frac{
        \int_{A_f(x)}
        (z-z_{c,k})^2\overline{C}_k\,\mathrm{d}A
    }{
        \int_{A_f(x)}\overline{C}_k\,\mathrm{d}A
    }.
    \label{eq:vertical_width}
\end{equation}
The centroids and dispersion widths are normalised
by $H_{\mathrm{ref}}$.

To quantify the vertical distribution of the plume,
the fraction of the cross-sectionally integrated
concentration below the reference height is defined as

\begin{equation}
    f_{H,k}(x)=
    \frac{
        \int_{A_f(x)\cap\{z<H_{\mathrm{ref}}\}}
        \overline{C}_k\,\mathrm{d}A
    }{
        \int_{A_f(x)}
        \overline{C}_k\,\mathrm{d}A
    }.
    \label{eq:below_reference_height}
\end{equation}
This quantity characterises the redistribution of
pollutants between the regions below and above
the reference height.

\subsubsection{Dispersion anisotropy and local scaling}

The anisotropy of plume spreading is quantified
using the ratio of the lateral to vertical
dispersion widths,

\begin{equation}
    R_{\sigma,k}(x)=
    \frac{\sigma_{y,k}(x)}{\sigma_{z,k}(x)},
    \label{eq:dispersion_width_ratio}
\end{equation}
and a bounded anisotropy parameter,

\begin{equation}
    A_{\sigma,k}(x)=
    \frac{\sigma_{y,k}^2-\sigma_{z,k}^2}
         {\sigma_{y,k}^2+\sigma_{z,k}^2}.
    \label{eq:dispersion_anisotropy}
\end{equation}
Positive values of $A_{\sigma,k}$ indicate preferential
lateral spreading, whereas negative values indicate
preferential vertical spreading. A value of zero
corresponds to equal dispersion widths in the two
directions.

To examine departures from a single power-law
description of plume development, local scaling
exponents are defined as

\begin{align}
    \alpha_k(\xi)
    &=-\frac{\mathrm{d}\ln C_{\max,k}^*}
             {\mathrm{d}\ln \xi},
    \label{eq:dilution_exponent}
    \\
    \beta_{y,k}(\xi)
    &=\frac{\mathrm{d}\ln
        (\sigma_{y,k}/H_{\mathrm{ref}})}
        {\mathrm{d}\ln \xi},
    \label{eq:lateral_exponent}
    \\
    \beta_{z,k}(\xi)
    &=\frac{\mathrm{d}\ln
        (\sigma_{z,k}/H_{\mathrm{ref}})}
        {\mathrm{d}\ln \xi}.
    \label{eq:vertical_exponent}
\end{align}
These local exponents characterise the spatially
varying rates of plume dilution and spreading
without imposing a universal scaling law throughout
the heterogeneous urban neighbourhood.

\subsubsection{Persistence of release-height effects}

The persistence of release-height effects is examined
by comparing the downstream evolution of the dispersion
metrics for sources sharing the same horizontal
release location.

For a positive plume quantity $q$, the relative spread across
the three upstream release heights is defined at each
streamwise position as
\begin{equation}
    \mathcal{M}_q(x)=
    \frac{
        \max_{k\in\{\mathrm{E1},\mathrm{E2},\mathrm{E3}\}}q_k(x)
        -\min_{k\in\{\mathrm{E1},\mathrm{E2},\mathrm{E3}\}}q_k(x)
    }{
        \tfrac{1}{3}\left[q_{\mathrm{E1}}(x)
        +q_{\mathrm{E2}}(x)+q_{\mathrm{E3}}(x)\right]
    }.
    \label{eq:source_height_memory}
\end{equation}
The metric is evaluated where the denominator is positive.
Its downstream evolution quantifies the persistence of
release-height effects for each plume quantity.

A decreasing $\mathcal{M}_q$ indicates a reduction
in the sensitivity of the corresponding dispersion
quantity to the initial release height.
Comparisons between different quantities allow
the persistence of release-height effects in plume
dilution, lateral spreading and vertical redistribution
to be distinguished.

\subsubsection{Mean advective and turbulent scalar transport}

The resolved scalar flux is decomposed into mean
advective and turbulent contributions according to

\begin{equation}
    \overline{u_i C_k}
    =
    \overline{u}_i\,\overline{C}_k
    +\overline{u_i'C_k'},
    \label{eq:scalar_flux_decomposition}
\end{equation}
where the overbar denotes temporal averaging and
the prime denotes fluctuations about the temporal
mean.

The corresponding dimensionless flux components
are defined as

\begin{align}
    F_{i,k}^{\mathrm{adv},*}
    &=
    \frac{H_{\mathrm{ref}}^2}{\dot{m}_k}
    \overline{u}_i\,\overline{C}_k,
    \label{eq:advective_flux}
    \\
    F_{i,k}^{\mathrm{turb},*}
    &=
    \frac{H_{\mathrm{ref}}^2}{\dot{m}_k}
    \overline{u_i'C_k'}.
    \label{eq:turbulent_flux}
\end{align}
Particular attention is given to the lateral and
vertical components, which characterise pollutant
redistribution across the street network and
vertical exchange with the flow above the buildings.

The mean advective and resolved turbulent
contributions are examined separately to distinguish
transport associated with the mean flow from that
associated with resolved velocity--concentration
fluctuations. These quantities do not include the
molecular and subgrid-scale diffusive fluxes.

\section{Results and discussion}
\label{sec:results}

\subsection{Mean flow characteristics}
\label{sec:flow_characteristics}

Figure~\ref{fig:velocity_3d} shows the normalized magnitude
of the time-averaged velocity vector in the central
longitudinal plane at the reference approach speed,
$U_{\mathrm{ref}}=2\,\mathrm{m\,s^{-1}}$.
The sensitivity of the simulation results to grid
resolution is assessed in
\ref{app:grid_sensitivity}.
The successive arrangement of buildings produces
alternating regions of low and high velocity associated
with wake recirculation and flow channeling through
open passages \citep{Coceal2014,Belcher2015}.
Variations in building height further modify the vertical
extent of these velocity deficits, with several wakes
extending above neighboring lower roofs. Consequently,
the transition between the sheltered canopy flow and
the faster overlying flow occurs at different elevations
along the array. At a given height, a plume may therefore
encounter successive regions of wake recirculation,
flow acceleration, and rooftop shear as it traverses
the neighborhood.

\begin{figure}[tbp]\singlespacing\small
    \centering
    \includegraphics[width=\linewidth,height=0.76\textheight,keepaspectratio]
    {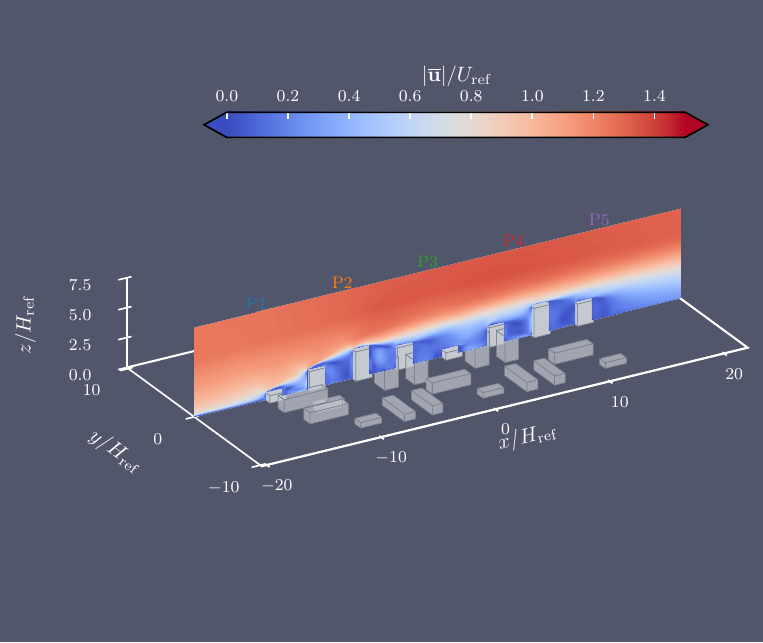}
    \caption{Normalized magnitude of the time-averaged
    velocity vector,
    $|\overline{\boldsymbol{u}}|/U_{\mathrm{ref}}$,
    in the central longitudinal plane
    ($y/H_{\mathrm{ref}}=0$) at
    $U_{\mathrm{ref}}=2\,\mathrm{m\,s^{-1}}$.
    P1--P5 mark the stations used for the vertical
    profiles in figure~\ref{fig:velocity_profiles}.
    Buildings intersecting the plane are opaque.
    The remaining buildings are semi-transparent.}
    \label{fig:velocity_3d}
\end{figure}

The streamwise velocity field exhibits successive regions
of flow deceleration, local flow reversal, and velocity
recovery within the building layer
(figure~\ref{fig:velocity_profiles}\textit{a}).
At $z/H_{\mathrm{ref}}=1$,
$\overline{u}/U_{\mathrm{ref}}$ is approximately $0.8$
at P1 and close to zero at P2--P5
(figure~\ref{fig:velocity_profiles}\textit{d}).
This pronounced velocity deficit reflects the sheltering
effect of successive buildings and reduces the local
capacity for downstream advective transport.
The rapid increase in streamwise velocity between
$z/H_{\mathrm{ref}}\approx1.5$ and $3$ indicates
strong vertical shear across the upper part of the
building layer, where interactions between building
wakes and the overlying flow promote vertical exchange
\citep{Raupach1996,Lim2022}.
Above $z/H_{\mathrm{ref}}\approx4.5$, the five
streamwise velocity profiles become more closely
grouped as the influence of individual buildings
diminishes.

The lateral and vertical velocity components reveal
the three-dimensional redistribution of the mean
flow around the buildings. The mean lateral velocity
changes sign within the building layer, reaching
$\overline{v}/U_{\mathrm{ref}}\approx0.06$ at P2
near $z/H_{\mathrm{ref}}=1.5$
(figure~\ref{fig:velocity_profiles}\textit{b},\textit{e}).
Although small relative to the reference wind speed,
lateral motion becomes locally important where the
streamwise velocity is strongly attenuated. Such
deflections facilitate scalar redistribution between
adjacent streets through flow branching and channeling
\citep{Belcher2015}.

The vertical velocity field exhibits adjacent regions
of upward and downward motion around the buildings
(figure~\ref{fig:velocity_profiles}\textit{c},\textit{f}).
At P2, $\overline{w}/U_{\mathrm{ref}}$ reaches approximately
$0.14$ near $z/H_{\mathrm{ref}}=3$, whereas the mean
vertical velocity at P4 and P5 is downward at the same
elevation. The persistence of these differences above
the local rooftops is consistent with the vertical flow
deflections induced by buildings of varying heights
\citep{Fuka2018,Lim2022}.
These opposing vertical motions provide local pathways
for both the upward transport of scalar from within the
canopy and the downward penetration of elevated plumes.

\begin{figure*}[tbp]\singlespacing\small
    \centering
    \includegraphics[width=\linewidth,height=0.76\textheight,keepaspectratio]
    {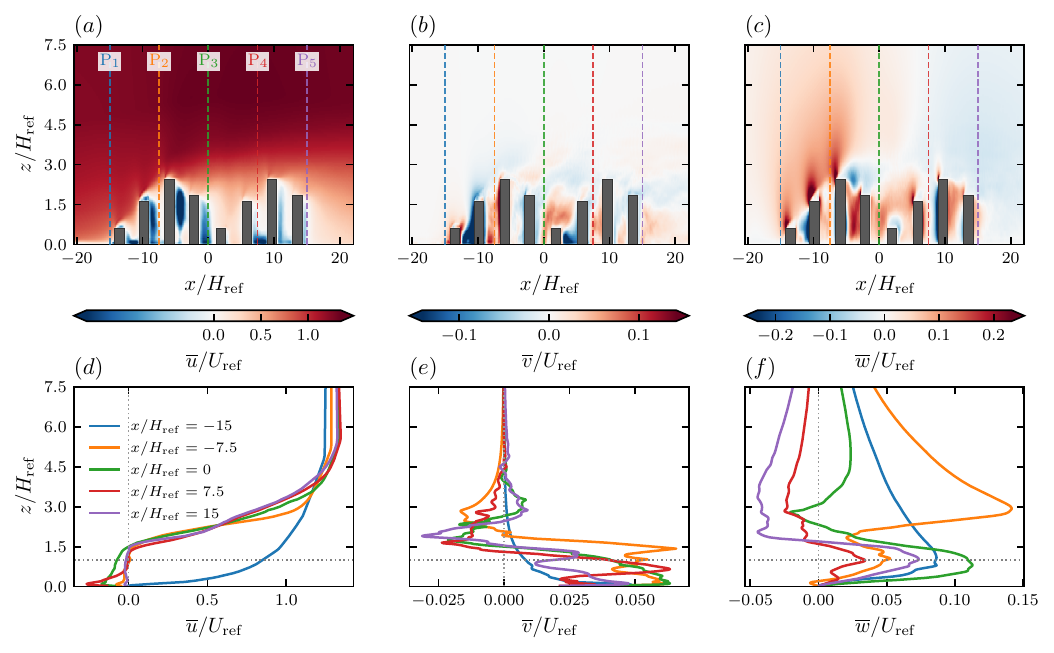}
    \caption{Mean velocity components in the central
    longitudinal plane ($y/H_{\mathrm{ref}}=0$).
    Panels (a--c) show the normalized streamwise,
    lateral, and vertical components, respectively.
    Panels (d--f) show the corresponding vertical
    profiles at stations P1--P5, located at
    $x/H_{\mathrm{ref}}=-15$, $-7.5$, $0$, $7.5$,
    and $15$, respectively. The horizontal dotted
    line in each profile panel marks
    $z/H_{\mathrm{ref}}=1$.}
    \label{fig:velocity_profiles}
\end{figure*}

The vertical variation in the relative importance of
streamwise, lateral, and vertical motion has direct
implications for the subsequent plume development.
Low-level releases encounter regions of reduced
streamwise velocity and pronounced local flow
deflection, whereas elevated releases initially
experience faster advection and interact with the
shear layers above individual buildings. For sources
within the array, the initial redistribution of scalar
depends additionally on whether the release occurs
in a ventilated street or a sheltered wake.
The influence of these contrasting flow environments
on scalar transport and dispersion is examined in
\S\ref{sec:external_dispersion} and
\S\ref{sec:internal_dispersion}, respectively.

\subsection{Dispersion of external pollutant releases}
\label{sec:external_dispersion}

\subsubsection{Spatial development of the pollutant plumes}
\label{sec:external_concentration}

The three upstream sources share the same horizontal
position and mass release rate, with release heights
of $z_s/H_{\mathrm{ref}}=0.2$, $1.0$, and $1.8$ for
E1, E2, and E3, respectively.
Figure~\ref{fig:external_instantaneous_3d} illustrates
the instantaneous three-dimensional concentration fields
at the reference wind speed
$U_{\mathrm{ref}}=2\,\mathrm{m\,s^{-1}}$.
Upstream of the building array, the plumes remain
relatively narrow and concentrated around their respective
release elevations. As they encounter successive rows of
buildings, their boundaries become increasingly irregular,
and the scalar spreads both laterally and vertically.
The deformation of the plumes reflects the interaction
between the approaching scalar field and the spatially
heterogeneous flow described in
\S\ref{sec:flow_characteristics}.

The initial development of the three plumes differs
with release height. The low-level plume E1 interacts
directly with the street network and building wakes,
whereas a larger portion of the elevated plume E3
initially passes above the lower buildings.
The division of the approaching flow around individual
buildings and its subsequent redistribution through
intersecting streets provide additional pathways for
lateral spreading
\citep{Branford2011,Belcher2015}.
Entrainment into recirculation regions and subsequent
release from building wakes can further broaden the
region occupied by the scalar
\citep{Coceal2014}.

\begin{figure*}[tbp]\singlespacing\small
    \centering
    \includegraphics[width=\linewidth,height=0.76\textheight,keepaspectratio]
    {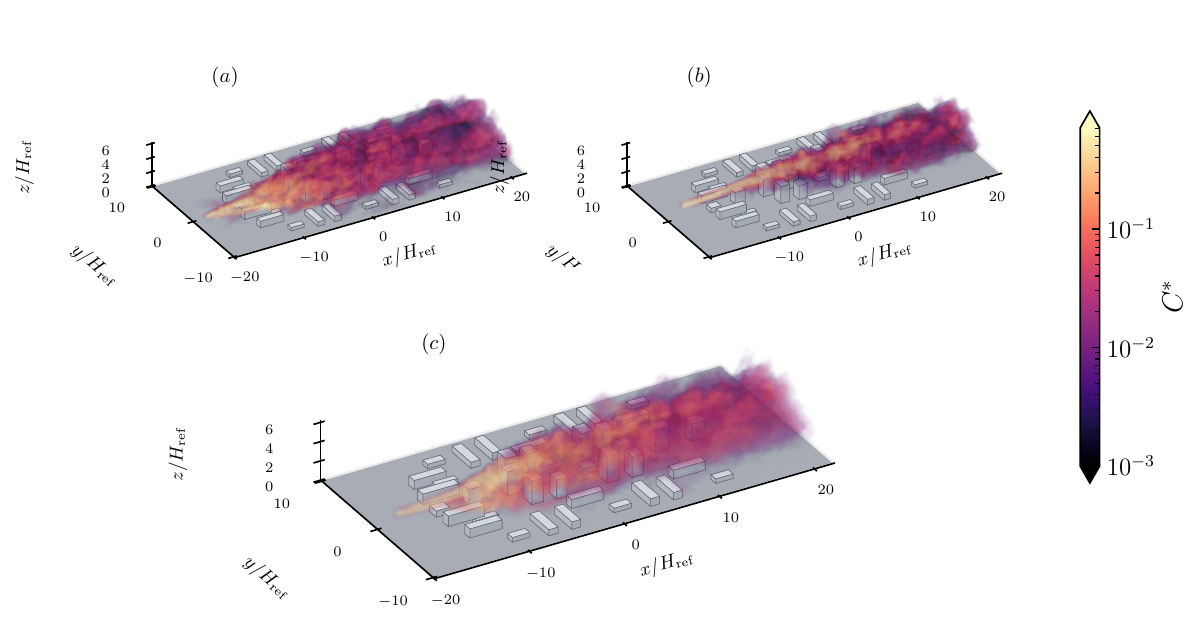}
    \caption{Three-dimensional visualizations of the
    instantaneous normalized scalar concentration $C^*$
    at the reference wind speed
    $U_{\mathrm{ref}}=2\,\mathrm{m\,s^{-1}}$ for
    (a) E1 ($z_s/H_{\mathrm{ref}}=0.2$),
    (b) E3 ($z_s/H_{\mathrm{ref}}=1.8$), and
    (c) E2 ($z_s/H_{\mathrm{ref}}=1.0$).
    All panels use the same concentration color scale.}
    \label{fig:external_instantaneous_3d}
\end{figure*}

The influence of release height on near-ground dispersion
is particularly apparent in the instantaneous horizontal
sections at $z/H_{\mathrm{ref}}=0.2$
(figure~\ref{fig:external_mean}\textit{a}--\textit{c}).
For E1, elevated concentrations extend across several
streets in the upstream portion of the array.
Scalar from E2 also reaches this elevation within the
array, whereas appreciable concentrations from E3
appear farther downstream. The delayed penetration
of E3 toward the ground reflects the greater vertical
distance over which the scalar must be redistributed
before reaching the lower portion of the canopy.
The building-induced changes in vertical transport
across successive streets influence this redistribution,
as observed for passive-scalar dispersion across
rural-to-urban transitions \citep{Tomas2017}.

The time-averaged concentration fields retain these
release-height-dependent differences
(figure~\ref{fig:external_mean}\textit{d}--\textit{l}).
At $z/H_{\mathrm{ref}}=0.2$, the mean plume from E1
extends farther laterally across the street network
than those from E2 and E3. The relatively weak
streamwise flow within the lower canopy provides
more time for lateral redistribution over a given
downstream distance. In addition, the repeated
interaction of the low-level plume with building wakes
can increase its effective lateral extent through
entrainment and subsequent redistribution of scalar
\citep{Philips2013,Coceal2014}.
For E3, the higher streamwise velocities encountered
above the lower roofs favor downstream advection,
and the plume remains comparatively narrow over
the upstream portion of the array.

The mean centerline concentration profiles further
illustrate the vertical redistribution of scalar
(figure~\ref{fig:external_mean}\textit{m}--\textit{o}).
For E1, the concentration initially reaches its
maximum near the ground and subsequently increases
at higher elevations as the plume develops.
For E3, the opposite sequence is observed, with
elevated concentrations first appearing at the
release height and subsequently developing at
lower elevations. Farther downstream, the mean
centerline concentrations at the three sampled
heights become increasingly similar for each release.
Nevertheless, differences in the lateral extent of
the mean plumes remain visible beyond the building
array. This distinction suggests that the influence
of release height may persist over different
downstream distances in the lateral and vertical
directions.

\begin{figure*}[tbp]\singlespacing\small
    \centering
    \includegraphics[width=\linewidth,height=0.76\textheight,keepaspectratio]
    {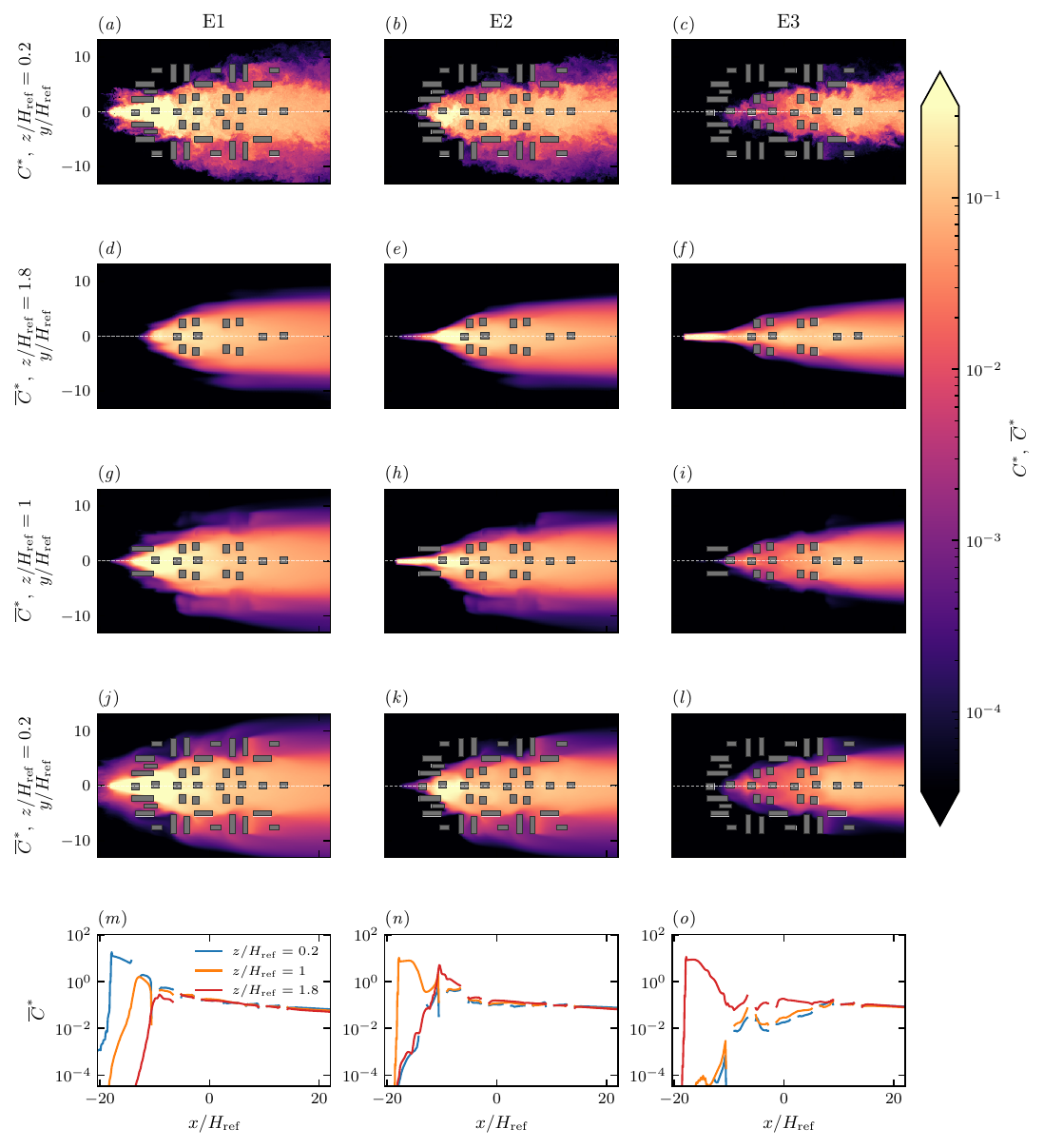}
    \caption{Normalized scalar concentration for E1,
    E2, and E3 (columns, left to right).
    Panels (a--c) show the instantaneous concentration
    $C^*$ at $z/H_{\mathrm{ref}}=0.2$.
    Panels (d--f), (g--i), and (j--l) show the mean
    concentration $\overline{C}^{*}$ at
    $z/H_{\mathrm{ref}}=1.8$, $1.0$, and $0.2$,
    respectively. Panels (m--o) show streamwise
    profiles of $\overline{C}^{*}$ at
    $y/H_{\mathrm{ref}}=0$ for all three elevations.
    White dashed lines indicate the profile locations.
    Gray regions indicate building cross-sections.}
    \label{fig:external_mean}
\end{figure*}

To investigate the transport mechanisms underlying
these differences, the mean advective and resolved
turbulent scalar fluxes are examined at the reference
building height in the following subsection.

\subsubsection{Mean advective and turbulent scalar transport}
\label{sec:external_scalar_transport}

Figure~\ref{fig:external_scalar_flux} compares the lateral
and vertical components of the resolved turbulent scalar
flux at $z/H_{\mathrm{ref}}=1.0$, together with the
streamwise profiles of the vertical mean advective and
resolved turbulent contributions along the centerline.

For E1 and E2, the lateral turbulent flux is predominantly
positive on the positive-$y$ side of the plume and negative
on the negative-$y$ side over substantial portions of the
array (figure~\ref{fig:external_scalar_flux}\textit{a}--\textit{c}).
This spatial organization indicates outward turbulent
transport on either side of the plume, complementing the
lateral redistribution associated with flow branching
around buildings \citep{Branford2011,Belcher2015}.
The weaker lateral turbulent flux for E3 at this elevation
is consistent with its limited penetration into the lower
canopy over the upstream portion of the array.

The vertical turbulent flux exhibits a pronounced
dependence on release height
(figure~\ref{fig:external_scalar_flux}\textit{d}--\textit{f}).
For E1, predominantly positive values indicate upward
transport of scalar originating near the ground.
Conversely, the predominantly negative flux for E3
indicates downward transport of scalar from above the
reference height. For E2, the coexistence of positive
and negative fluxes reflects the spatial variability
of vertical exchange around individual buildings.
Such sensitivity to source elevation is consistent
with the dependence of turbulent scalar fluxes on
the relative positions of the source and the mixing
region \citep{FackrellRobins1982}.

The centerline profiles reveal substantial spatial
variations in the vertical mean advective flux,
including repeated changes in sign associated with
building-induced upward and downward motions
(figure~\ref{fig:external_scalar_flux}\textit{g}--\textit{i}).
The mean advective and resolved turbulent contributions
locally oppose one another, illustrating the importance
of considering both mechanisms when evaluating vertical
scalar exchange in heterogeneous building arrays
\citep{Fuka2018,Lim2022}.
The direction of the turbulent flux alone is insufficient
to establish countergradient transport, which additionally
depends on the local mean concentration gradient
\citep{Shig2026}.

\begin{figure*}[tbp]\singlespacing\small
    \centering
    \includegraphics[width=\linewidth,height=0.76\textheight,keepaspectratio]
    {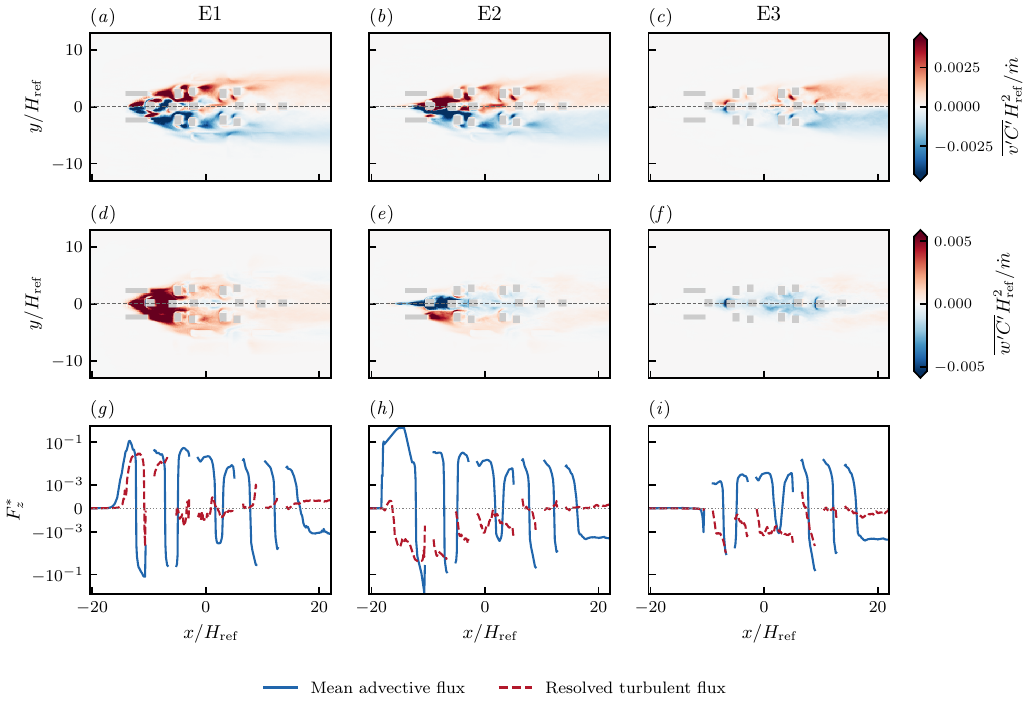}
    \caption{Normalized scalar fluxes for E1, E2, and E3
    (columns, left to right) at $z/H_{\mathrm{ref}}=1.0$.
    Panels (a--c) and (d--f) show the lateral and vertical
    components of the resolved turbulent flux, respectively.
    Panels (g--i) show streamwise profiles of the vertical
    mean advective (blue solid lines) and resolved turbulent
    (red dashed lines) fluxes at $y/H_{\mathrm{ref}}=0$.
    The profiles use a symmetric logarithmic scale.}
    \label{fig:external_scalar_flux}
\end{figure*}
The opposite signs of the resolved vertical
turbulent scalar flux for E1 and E3 indicate
that turbulent exchange acts in different
directions depending on the initial position
of the scalar relative to the canopy.

For the low-level release, upward turbulent
transport promotes the redistribution of scalar
towards the overlying flow. For the elevated
release, downward turbulent transport facilitates
the penetration of scalar into the canopy.
These opposing transport tendencies are consistent
with the progressive reduction in the separation
between the vertical plume centroids.

Lateral redistribution follows a different
spatial organization. Scalar released within
the building layer encounters successive flow
divisions, street channeling and wake
recirculation, which provide multiple pathways
for lateral displacement. An elevated plume
initially experiences weaker interaction with
these building-scale motions and penetrates
the canopy farther downstream.

The resulting difference in the cumulative
exposure of the plumes to heterogeneous
canopy motions provides a possible explanation
for the greater persistence of release-height
effects in the lateral direction.

\subsubsection{Plume development and dispersion anisotropy}
\label{sec:dispersion_anisotropy}

Figure~\ref{fig:external_plume_development} presents
the evolution of the cross-sectional plume characteristics
with normalized distance from the source,
$\xi=(x-x_s)/H_{\mathrm{ref}}$.

The maximum mean concentration decreases rapidly for
E1 near the source, whereas E3 maintains a higher peak
over much of the building array
(figure~\ref{fig:external_plume_development}\textit{a}).
The more rapid dilution of E1 coincides with its greater
lateral expansion during the early stages of plume
development. Interaction with building wakes and
recirculation regions can increase the effective
plume width through the entrainment and subsequent
release of scalar \citep{Coceal2014,Philips2013}.
The cross-sectional concentration integral exhibits
pronounced variations within the array, particularly
for E1 and E2, reflecting the spatial variability
of the streamwise flow
(figure~\ref{fig:external_plume_development}\textit{b}).
Farther downstream, the concentration integrals approach
one another, while differences in peak concentration
persist. The remaining differences in peak concentration
are therefore associated with the spatial distribution
of scalar across each section.

The vertical plume centroids follow distinct trajectories
through the array
(figure~\ref{fig:external_plume_development}\textit{c}).
The centroid of E1 rises progressively from near the
ground, whereas that of E3 initially reaches approximately
$2.8H_{\mathrm{ref}}$ before descending toward the
downstream edge of the array. The initial rise of E3
is consistent with the upward flow deflection around
the upstream buildings identified in
\S\ref{sec:flow_characteristics}.
The subsequent convergence of the centroids reflects
the combined influence of mean advection and turbulent
vertical exchange. At the farthest downstream section,
the three centroids approach $1.9H_{\mathrm{ref}}$,
and the fraction of the cross-sectional concentration
integral below $H_{\mathrm{ref}}$ approaches $0.31$
(figure~\ref{fig:external_plume_development}\textit{f}).

The lateral and vertical plume widths exhibit distinct
responses to release height
(figure~\ref{fig:external_plume_development}\textit{d},\textit{e}).
The lateral width of E1 increases rapidly within the
array, while E3 undergoes a more gradual expansion.
At the farthest downstream section,
$\sigma_y/H_{\mathrm{ref}}$ is approximately $3.27$,
$2.88$, and $2.50$ for E1, E2, and E3, respectively.
The lowest release therefore produces a plume
approximately $31\%$ wider than the highest release.
At the same section, the vertical widths of all three
plumes approach $1.28H_{\mathrm{ref}}$.

The greater sensitivity of lateral dispersion to the
initial release conditions is consistent with the
behavior observed for sources within urban-like
canopies \citep{Philips2013}. The present results
further demonstrate that differences in lateral width
established during passage through a finite building
array persist beyond its downstream edge, even after
the vertical plume characteristics have nearly converged.

\begin{figure*}[tbp]\singlespacing\small
    \centering
    \includegraphics[width=\linewidth,height=0.76\textheight,keepaspectratio]
    {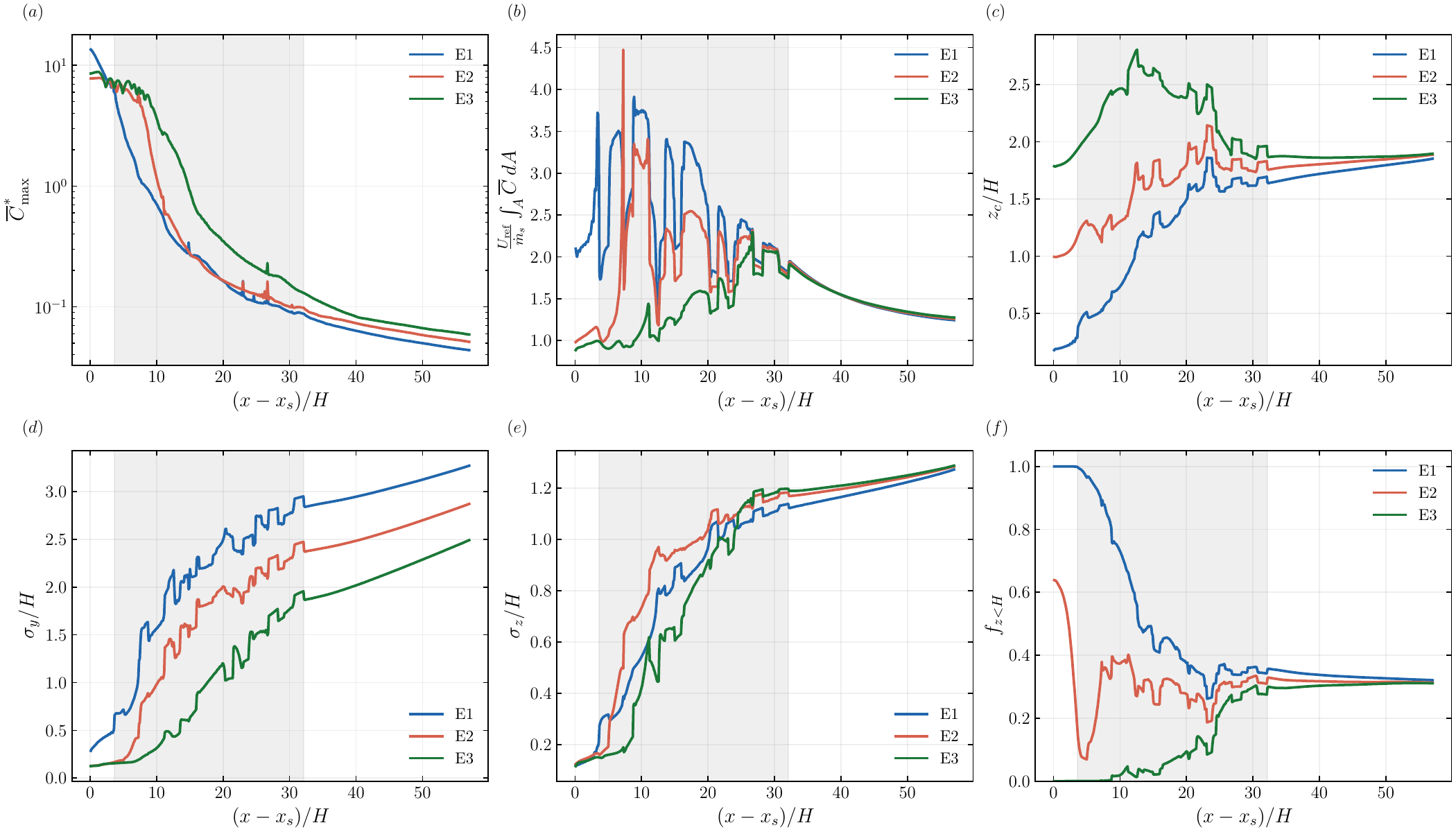}
    \caption{Streamwise evolution of plume characteristics for
    E1--E3. Panels (a--f) show the normalised maximum mean
    concentration, normalised cross-sectional concentration
    integral, vertical centroid, lateral width, vertical width
    and fraction of the cross-sectional concentration integral
    below $H_{\mathrm{ref}}$, respectively. Shading marks the
    streamwise extent of the building array.
    Here, $H=H_{\mathrm{ref}}$.}
    \label{fig:external_plume_development}
\end{figure*}

\subsubsection{Downstream persistence of release-height effects}
\label{sec:source_height_memory}

The evolution of the dispersion width ratio
$R_\sigma=\sigma_y/\sigma_z$ quantifies the anisotropy
of the three plumes
(figure~\ref{fig:dispersion_anisotropy}\textit{a}).
For E1, the lateral width exceeds the vertical width
throughout the sampled domain. For E2 and E3,
$R_\sigma$ temporarily falls below unity within the
array, indicating intervals of greater vertical than
lateral extent. These differences are consistent with
the enhanced opportunity for lateral redistribution
of low-level plumes through interconnected streets
and building wakes \citep{Branford2011,Belcher2015}.

Beyond the array, $R_\sigma$ remains close to $2.5$
for E1, while the ratios for E2 and E3 continue to
increase. At the farthest downstream section,
$R_\sigma$ reaches approximately $2.57$, $2.24$,
and $1.94$ for E1, E2, and E3, respectively.
Since the vertical widths have nearly converged,
the remaining differences in dispersion anisotropy
arise primarily from the lateral extent of the plumes.

The relative inter-source spread $\mathcal{M}_q$,
defined in \eqref{eq:source_height_memory}, provides
a direct measure of the downstream persistence of
release-height effects
(figure~\ref{fig:dispersion_anisotropy}\textit{b},\textit{c}).
The spreads in vertical centroid, vertical width,
and the fraction of scalar below $H_{\mathrm{ref}}$
decrease substantially through the array and approach
zero at the farthest downstream section. The spread
in lateral width decreases more gradually and remains
approximately $0.27$ at the same section. The maximum
mean concentration also retains a measurable dependence
on release height despite the near convergence of
the cross-sectional concentration integrals.

To distinguish differences in absolute plume dimensions
from differences in their relative growth rates, the
local scaling exponents $\alpha$, $\beta_y$, and
$\beta_z$, defined in
\eqref{eq:dilution_exponent}--\eqref{eq:vertical_exponent},
are examined. The exponents are estimated by local
least-squares regression in logarithmic coordinates
using a centered moving window of width $\Delta\xi=4$.
Only complete windows containing at least ten valid
data points are retained.

\begin{figure*}[tbp]\singlespacing\small
    \centering
    \includegraphics[width=\linewidth,
    height=0.76\textheight,keepaspectratio]
    {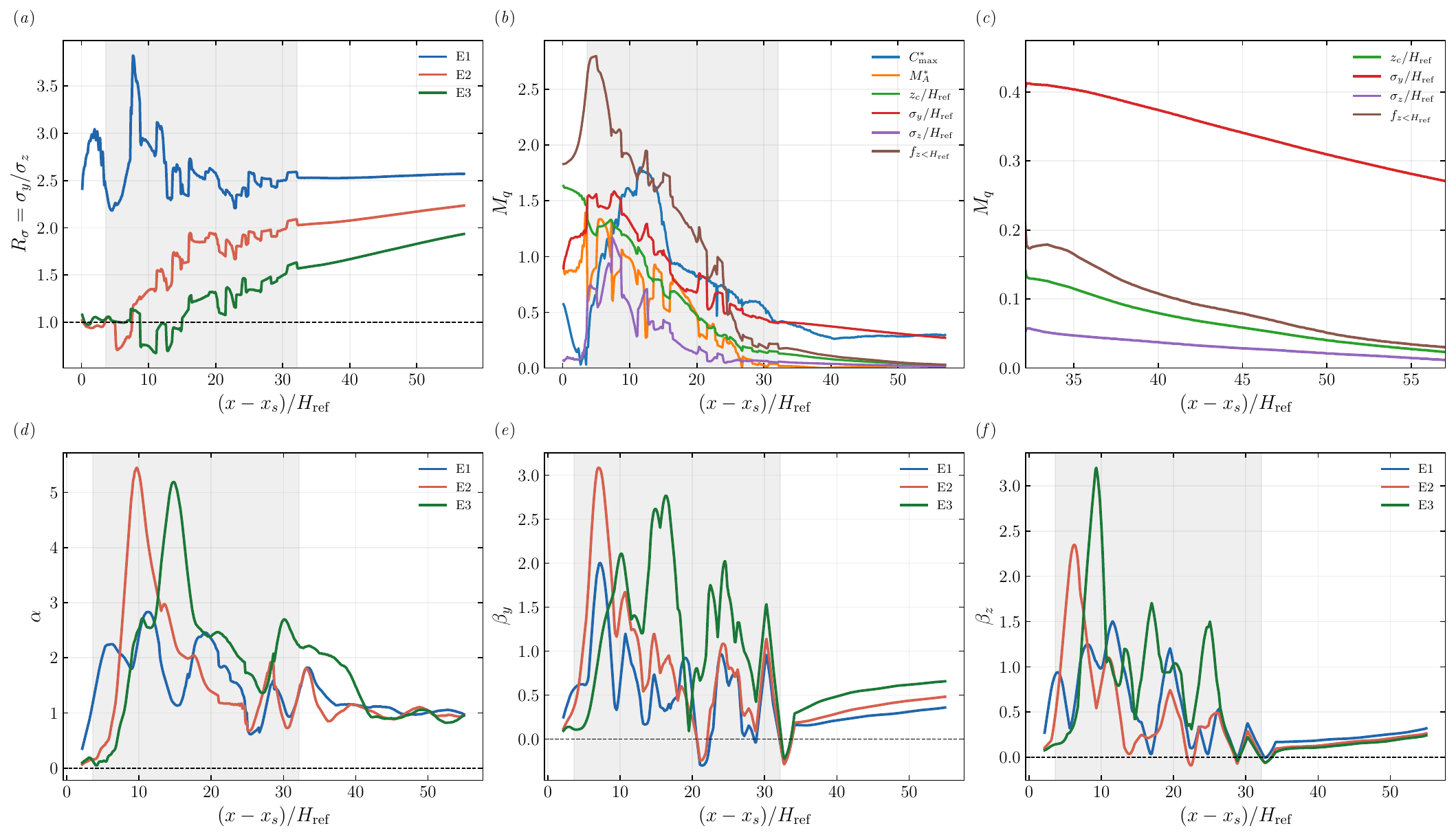}
    \caption{Streamwise evolution of plume anisotropy,
    relative inter-source spread, and local scaling
    exponents for the upstream releases E1--E3.
    (\textit{a}) Plume width ratio
    $R_\sigma=\sigma_y/\sigma_z$.
    (\textit{b}) Relative inter-source spread
    $\mathcal{M}_q$ for six plume characteristics.
    (\textit{c}) Downstream detail for the vertical
    centroid, lateral and vertical widths, and the fraction
    of the cross-sectional concentration integral below
    $H_{\mathrm{ref}}$.
    (\textit{d}--\textit{f}) Local scaling exponents
    $\alpha$, $\beta_y$, and $\beta_z$, respectively.
    Shading marks the streamwise extent of the building
    array. The horizontal dashed lines indicate equal
    lateral and vertical widths in (\textit{a}) and zero
    local scaling exponents in (\textit{d}--\textit{f}).}
    \label{fig:dispersion_anisotropy}
\end{figure*}

The local scaling exponents exhibit pronounced spatial
variations within the building array
(figure~\ref{fig:dispersion_anisotropy}\textit{d}--\textit{f}).
The locations and magnitudes of the peaks in $\alpha$
depend on release height, reflecting differences in
the interaction of each plume with successive building
wakes. Beyond the array, $\alpha$ approaches unity
for all three releases, indicating increasingly
similar relative rates of peak concentration decay
despite the remaining differences in absolute
concentration.

The lateral and vertical spreading exponents exhibit
distinct downstream behavior. The values of $\beta_z$
become similar for the three releases, consistent with
the convergence of their vertical widths. By contrast,
$\beta_y$ remains systematically larger for E3 than
for E1 throughout the downstream region, despite the
smaller lateral width of E3. A similar distinction
between absolute plume width and subsequent spreading
rate has been observed for releases within urban-like
canopies, where enhanced near-source mixing produces
a greater initial lateral extent for lower releases
\citep{Philips2013}. To examine how differences in local spreading rates
affect the persistence of release-height effects,
we introduce the directional plume width ratio
between the lowest and highest upstream releases,

\begin{equation}
    \mathcal{R}_i(\xi)
    =
    \frac{\sigma_{i,\mathrm{E1}}(\xi)}
         {\sigma_{i,\mathrm{E3}}(\xi)},
    \qquad i\in\{y,z\}.
    \label{eq:directional_width_ratio}
\end{equation}

From the definitions of the local spreading
exponents, the streamwise evolution of this
ratio satisfies

\begin{equation}
    \frac{\mathrm{d}\ln\mathcal{R}_i}
         {\mathrm{d}\ln\xi}
    =
    \beta_{i,\mathrm{E1}}
    -
    \beta_{i,\mathrm{E3}}
    =
    \Delta\beta_i.
    \label{eq:directional_ratio_evolution}
\end{equation}

Integrating from the downstream edge of the
building array, $\xi_e$, yields

\begin{equation}
    \mathcal{R}_i(\xi)
    =
    \mathcal{R}_i(\xi_e)
    \exp\left[
    \int_{\xi_e}^{\xi}
    \Delta\beta_i(\xi')
    \,\mathrm{d}\ln\xi'
    \right].
    \label{eq:integrated_directional_ratio}
\end{equation}

Equation~\eqref{eq:integrated_directional_ratio}
separates the plume width contrast established
during passage through the canopy from the
cumulative contribution of differences in
subsequent relative spreading rates.
The first term characterizes the influence of
the transport history within the heterogeneous
flow, whereas the exponential term describes
the downstream evolution of this contrast.

An important consequence of this relation is
that the convergence of local spreading exponents
does not necessarily imply the convergence of
plume widths. When $\Delta\beta_i$ vanishes,
the corresponding width ratio remains constant,
irrespective of its magnitude. Equality of the two plume widths at a given downstream position requires

\begin{equation}
    \int_{\xi_e}^{\xi}
    \Delta\beta_i(\xi')
    \,\mathrm{d}\ln\xi'
    =
    -\ln\mathcal{R}_i(\xi_e).
    \label{eq:width_relaxation_condition}
\end{equation}

For the present upstream releases, the lateral
spreading exponent of E3 exceeds that of E1
throughout the sampled downstream region,
giving $\Delta\beta_y<0$. Consequently, the
relative difference in lateral plume width
progressively decreases. However, the accumulated
difference in spreading rates is insufficient
to eliminate the lateral width contrast
established within the canopy. At the farthest
downstream section, $\mathcal{R}_y\approx1.31$,
whereas $\mathcal{R}_z\approx1$.

The distinct evolution of these two ratios
highlights the directional dependence of the
relaxation of source-height effects. Although
the initial displacement of the sources is
entirely vertical, its downstream influence
is retained predominantly in the lateral
distribution of scalar. This behavior is
consistent with the different transport
pathways experienced by the plumes within
the canopy, where flow separation, lateral
channeling and wake recirculation redistribute
scalar across the building array.

More generally, the downstream geometry of
a passive-scalar plume reflects both the
redistribution accumulated during its passage
through a heterogeneous turbulent flow and
the subsequent evolution of its directional
spreading rates. The near convergence of
vertical plume statistics alone therefore
provides an incomplete measure of the loss
of sensitivity to initial release conditions.

For urban dispersion modeling, this distinction
implies that predictions based solely on local
flow conditions and downstream distance may
overlook persistent differences in the lateral
extent of pollutant exposure. The influence
of the local flow environment on this
release-height dependence is examined for
sources within the building array in the
following subsection.

\subsection{Dispersion from sources within the building array}
\label{sec:internal_dispersion}

For releases upstream of the building array, the plume
undergoes successive interactions with building-induced
flow disturbances before reaching the interior of the
neighborhood. For internal releases, these interactions
begin immediately at the source, making the local flow
environment particularly important during the initial
stages of dispersion.

The four internal releases comprise two pairs at different
horizontal locations. At the street location~A, L1 and L2
release scalar at $z_s/H_{\mathrm{ref}}=0.2$ and $1.0$,
respectively. At location~B, L3 and L4 release scalar
at the same two heights within a building wake.
The local mean streamwise velocities at L1 and L2 are
approximately $1.56$ and $1.83\,\mathrm{m\,s^{-1}}$,
respectively, compared with $-0.07$ and
$0.31\,\mathrm{m\,s^{-1}}$ at L3 and L4.
The two locations therefore represent distinct advective
environments, allowing the influence of release height
to be examined under conditions of relatively strong
street-level flow and weak or locally reversed wake flow.

\subsubsection{Near-source dispersion and scalar transport}
\label{sec:internal_local_flow}

Figure~\ref{fig:internal_3d} shows the instantaneous
three-dimensional concentration fields for the four
internal releases. Near each source, elevated
concentrations occupy a relatively compact region.
As the plumes develop through the array, their boundaries
become increasingly irregular, and the scalar spreads
both between and above the surrounding buildings.
For both low-level releases, L1 and L3, appreciable
concentrations extend above the surrounding rooftops
farther downstream, illustrating the vertical
redistribution of scalar initially released within
the lower canopy.

The interaction between the developing plumes and
successive buildings produces spatially heterogeneous
concentration distributions. Flow branching around
building corners and the intermittent entrainment of
scalar into building wakes provide mechanisms for
redistributing scalar across neighboring streets
\citep{Branford2011,Belcher2015}. The relative importance
of these processes depends on the flow encountered
immediately after release.

\begin{figure*}[tbp]\singlespacing\small
    \centering
    \includegraphics[width=\linewidth,
    height=0.76\textheight,keepaspectratio]
    {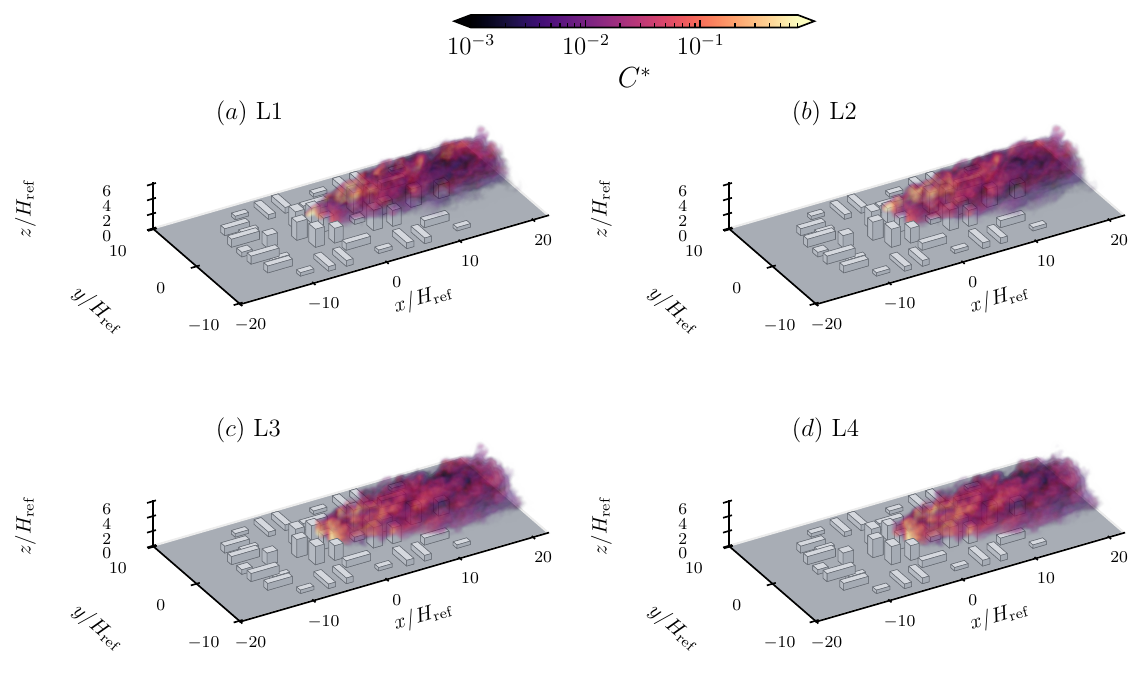}
    \caption{Three-dimensional visualizations of the
    instantaneous normalized scalar concentration $C^*$
    for (a) L1, (b) L2, (c) L3, and (d) L4.
    L1 and L3 release scalar at
    $z_s/H_{\mathrm{ref}}=0.2$, and L2 and L4 release
    scalar at $z_s/H_{\mathrm{ref}}=1.0$.
    All panels use the same concentration color scale.}
    \label{fig:internal_3d}
\end{figure*}

The instantaneous horizontal sections at
$z/H_{\mathrm{ref}}=0.2$ reveal localized regions of
elevated concentration near the sources and irregular
plume boundaries throughout the array
(figure~\ref{fig:internal_mean}\textit{a}--\textit{d}).
The time-averaged fields reveal a clearer distinction
between the street and wake releases
(figure~\ref{fig:internal_mean}\textit{e}--\textit{p}).
At location~A, the relatively strong streamwise flow
advects the scalar downstream, producing a sharp
decrease in mean concentration immediately upstream
of the source. At location~B, appreciable mean
concentrations extend upstream of both L3 and L4
(figure~\ref{fig:internal_mean}\textit{q}--\textit{t}).

The upstream extension of the wake plumes is consistent
with the weak streamwise flow at location~B and the
local flow reversal at L3. Scalar entrained into
recirculation regions can remain within the wake
before being released into the surrounding flow,
effectively creating a spatially distributed secondary
source \citep{Coceal2014,Branford2011}.
This mechanism provides a physical explanation for
the simultaneous occurrence of elevated near-source
concentrations and an extended concentration footprint
around the wake releases.

\begin{figure*}[tbp]\singlespacing\small
    \centering
    \includegraphics[width=\linewidth,
    height=0.76\textheight,keepaspectratio]
    {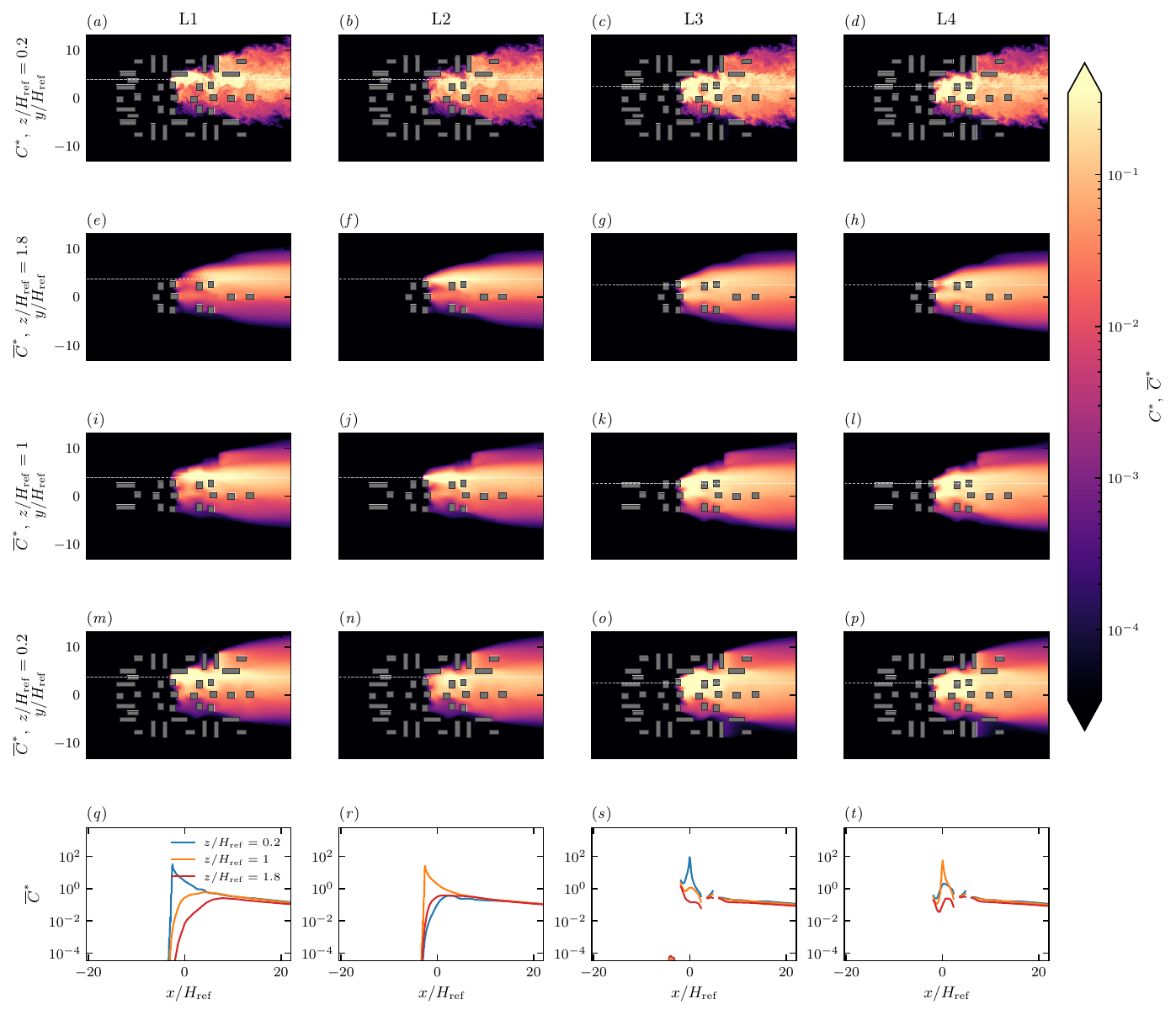}
    \caption{Normalized scalar concentration for L1--L4
    (columns, left to right). Panels (a--d) show the
    instantaneous concentration $C^*$ at
    $z/H_{\mathrm{ref}}=0.2$.
    Panels (e--h), (i--l), and (m--p) show the mean
    concentration $\overline{C}^{*}$ at
    $z/H_{\mathrm{ref}}=1.8$, $1.0$, and $0.2$,
    respectively. Panels (q--t) show streamwise profiles
    of $\overline{C}^{*}$ at the lateral coordinate of
    each source for all three elevations.
    White dashed lines mark the profile locations.
    Gray regions indicate building cross-sections.}
    \label{fig:internal_mean}
\end{figure*}

The resolved turbulent scalar fluxes provide further
insight into the influence of the local flow environment
on plume development
(figure~\ref{fig:internal_scalar_flux}).
At $z/H_{\mathrm{ref}}=1.0$, the lateral turbulent
fluxes exhibit predominantly opposite signs on either
side of the developing plumes
(figure~\ref{fig:internal_scalar_flux}\textit{a}--\textit{d}).
Despite local disturbances associated with individual
buildings, this spatial organization is consistent
with outward turbulent transport of scalar from
the plume interior.

The vertical turbulent flux exhibits a stronger
dependence on release height and source location
(figure~\ref{fig:internal_scalar_flux}\textit{e}--\textit{h}).
For L1 and L3, regions of positive vertical turbulent
flux indicate upward transport of scalar from the
lower canopy. Raising the source at location~A
substantially modifies the sign distribution of the
vertical turbulent flux, whereas appreciable upward
transport remains visible near both wake releases.
The sensitivity of vertical scalar exchange to the
relative position of the source and surrounding
buildings is consistent with the heterogeneous
transport observed around tall buildings
\citep{Fuka2018}.

The streamwise profiles further reveal that mean
advection and turbulent fluctuations can contribute
to vertical transport in opposing directions
(figure~\ref{fig:internal_scalar_flux}\textit{i}--\textit{l}).
For L3 and L4, upward resolved turbulent transport
occurs at several positions where the mean advective
flux is downward. Turbulent fluctuations can therefore
partially offset the downward transport associated
with the local mean flow. The resulting vertical
redistribution depends on the spatial balance between
these contributions and is sensitive to the position
of the source within the wake.

\begin{figure*}[tbp]\singlespacing\small
    \centering
    \includegraphics[width=\linewidth,
    height=0.76\textheight,keepaspectratio]
    {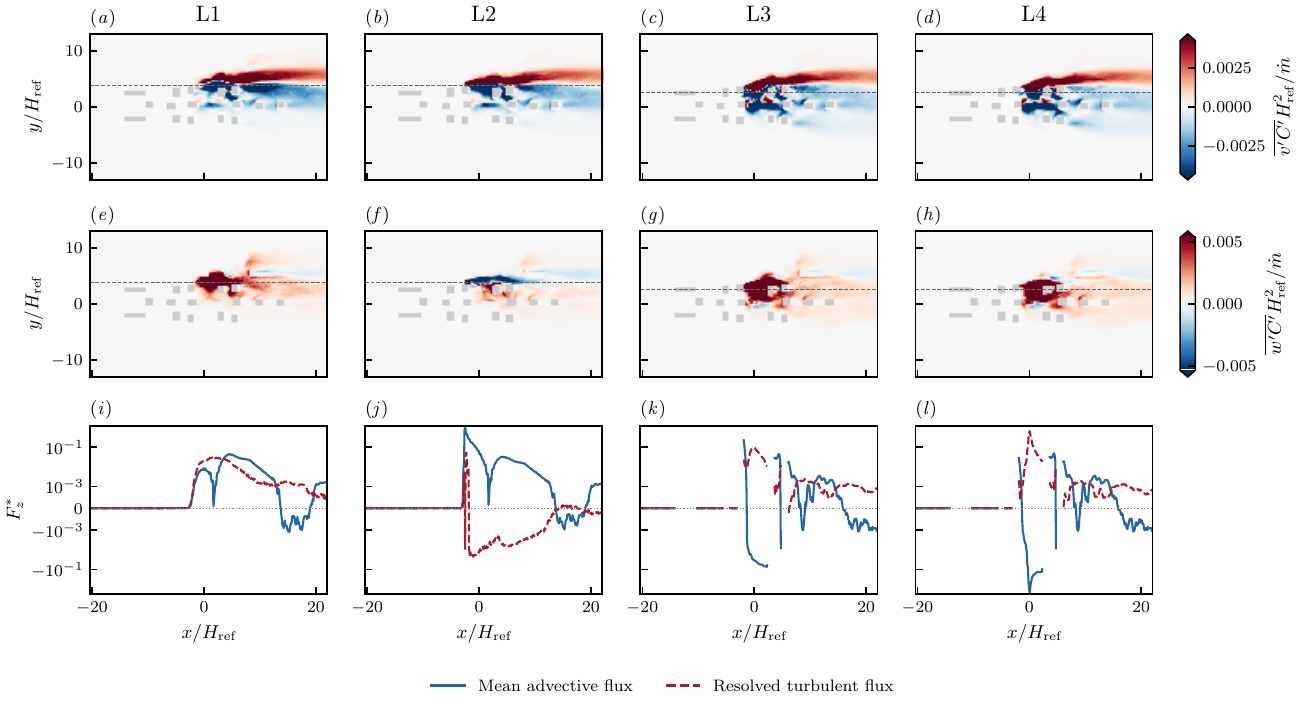}
    \caption{Normalized scalar fluxes for L1--L4
    (columns, left to right) at
    $z/H_{\mathrm{ref}}=1.0$.
    Panels (a--d) and (e--h) show the lateral and
    vertical components of the resolved turbulent
    flux, respectively. Panels (i--l) show streamwise
    profiles of the vertical mean advective flux
    (blue solid lines) and resolved turbulent flux
    (red dashed lines) along the dashed lines in
    the maps. The profiles use a symmetric
    logarithmic scale.}
    \label{fig:internal_scalar_flux}
\end{figure*}

\subsubsection{Downstream development and release-height dependence}
\label{sec:internal_release_height}

Figure~\ref{fig:internal_plume_development} presents
the cross-sectional plume characteristics as functions
of the normalized distance from each source,
$\xi=(x-x_s)/H_{\mathrm{ref}}$.
Since the two source locations have different
streamwise coordinates, the downstream edge of the
array occurs at different values of $\xi$.

The maximum mean concentration and the cross-sectional
concentration integral exhibit pronounced near-source
peaks at location~B, particularly for L3
(figure~\ref{fig:internal_plume_development}\textit{a},\textit{b}).
The accumulation of scalar near the wake source is
consistent with the limited downstream advection
and local recirculation identified in
\S\ref{sec:internal_local_flow}.
As the scalar is transported out of the immediate
wake region, the concentration decreases rapidly,
and the cross-sectional concentration integrals
approach a common downstream trend. The initially
strong dependence of these quantities on source
location therefore diminishes as the plumes develop.

The lateral plume widths exhibit a more persistent
dependence on source location
(figure~\ref{fig:internal_plume_development}\textit{d}).
At equal source-relative distances, the plumes from
location~B are generally wider than those from
location~A. The redistribution of scalar within
the wake can increase the effective lateral extent
of the source before the plume is advected farther
downstream, consistent with the influence of
near-source recirculation on subsequent plume
development \citep{Coceal2014,Philips2013}.
The relatively small differences between L1 and L2
and between L3 and L4 indicate that lateral spreading
is more sensitive to horizontal source location
than to release height for these two configurations.

The vertical plume characteristics reveal a different
response to source elevation
(figure~\ref{fig:internal_plume_development}\textit{c},
\textit{e},\textit{f}).
At location~A, L1 initially exhibits a lower vertical
centroid, a smaller vertical width, and a larger
fraction of scalar below $H_{\mathrm{ref}}$ than L2.
The relatively strong downstream advection at the
street location allows these differences in the
vertical distribution to persist over an appreciable
streamwise distance. As vertical mixing proceeds,
the differences between the two releases gradually
decrease.

At location~B, the corresponding differences between
L3 and L4 are generally smaller beyond the immediate
source region. The weak mean streamwise flow and
redistribution of scalar within the wake provide
greater opportunity for the two initially separated
concentration distributions to overlap before being
transported downstream. This interpretation is
consistent with the similar vertical turbulent
flux patterns observed near the wake releases in
figure~\ref{fig:internal_scalar_flux}\textit{g},\textit{h}.

The comparison with the upstream releases in
\S\ref{sec:external_dispersion} reveals an important
difference in the influence of initial release
conditions. For upstream sources, release height
determines the extent to which the approaching plume
interacts with the street network and building wakes.
For internal sources, the scalar is introduced directly
into a particular local flow environment. Consequently,
the horizontal source location can exert a persistent
influence on lateral plume development even when
the response to release height is relatively weak.

\begin{figure*}[tbp]\singlespacing\small
    \centering
    \includegraphics[width=\linewidth,
    height=0.76\textheight,keepaspectratio]
    {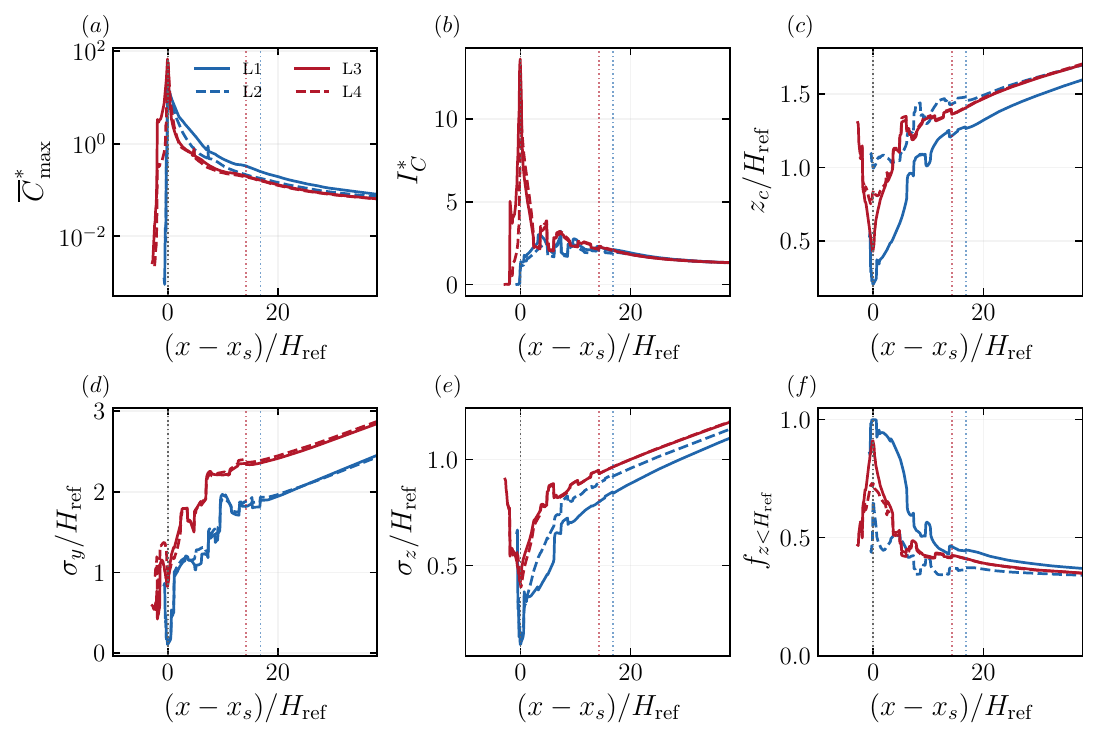}
    \caption{Streamwise development of plume
    characteristics for L1--L4. Panels (a--f) show
    the maximum mean concentration, cross-sectional
    concentration integral, vertical centroid, lateral
    width, vertical width, and fraction of the
    cross-sectional concentration integral below
    $H_{\mathrm{ref}}$, respectively.
    Blue and red curves correspond to locations A
    and B. Solid and dashed curves indicate release
    heights of $0.2H_{\mathrm{ref}}$ and
    $H_{\mathrm{ref}}$, respectively.
    The gray dotted line marks $\xi=0$.
    The colored dotted lines mark the downstream
    edge of the array relative to each source location.}
    \label{fig:internal_plume_development}
\end{figure*}

\subsubsection{Dependence of the height response on source location}
\label{sec:internal_interaction}

To quantify how the influence of release height varies
between the street and wake locations, the change in
each non-negative plume measure $q$ is normalized by
the mean of its values at the two release heights.
The normalized responses at locations A and B are
\begin{equation}
    R_q^A(\xi)=
    \frac{2[q_{\mathrm{L2}}(\xi)-q_{\mathrm{L1}}(\xi)]}
         {q_{\mathrm{L2}}(\xi)+q_{\mathrm{L1}}(\xi)},
    \label{eq:height_response_A}
\end{equation}
and
\begin{equation}
    R_q^B(\xi)=
    \frac{2[q_{\mathrm{L4}}(\xi)-q_{\mathrm{L3}}(\xi)]}
         {q_{\mathrm{L4}}(\xi)+q_{\mathrm{L3}}(\xi)}.
    \label{eq:height_response_B}
\end{equation}
A positive response indicates an increase in $q$
when the source is raised, while a negative response
indicates a decrease. Cross-sections with negligible
scalar concentrations or near-zero denominators
are excluded. The difference
\begin{equation}
    I_q(\xi)=R_q^B(\xi)-R_q^A(\xi)
    \label{eq:source_interaction}
\end{equation}
quantifies the dependence of the normalized
release-height response on source location at equal
distances from the respective sources.

At location~A, the responses of the maximum mean
concentration and the fraction of scalar below
$H_{\mathrm{ref}}$ are predominantly negative
throughout the near field
(figure~\ref{fig:internal_interaction}\textit{a}).
Both responses reach magnitudes of approximately
$0.7$ within the first few reference building heights
downstream of the source. Raising the release therefore
substantially reduces the near-field concentration
peak and the proportion of scalar occupying the
lower canopy. The positive response of the vertical
width over part of this region indicates that the
elevated release also promotes a broader vertical
distribution.

At location~B, the responses of the four plume
characteristics approach zero more rapidly beyond
the immediate source region
(figure~\ref{fig:internal_interaction}\textit{b}).
The weaker sensitivity to release height is consistent
with the redistribution of scalar within the
recirculating wake. Although the two sources are
vertically separated by $0.8H_{\mathrm{ref}}$,
their subsequent plume characteristics become
similar over a shorter downstream distance than
those at the street location.

The difference between the normalized responses,
$I_q$, is predominantly positive for the maximum
mean concentration and the fraction of scalar below
$H_{\mathrm{ref}}$ over the sampled downstream
range (figure~\ref{fig:internal_interaction}\textit{c}).
For the vertical width, negative values of $I_q$
over much of the near field reflect the stronger
increase in vertical spreading when the street
source is raised. The lateral width exhibits
comparatively small responses at both locations,
resulting in values of $I_q$ close to zero over
most of the downstream region.

\begin{figure*}[tbp]\singlespacing\small
    \centering
    \includegraphics[width=\linewidth,
    height=0.5\textheight,keepaspectratio]
    {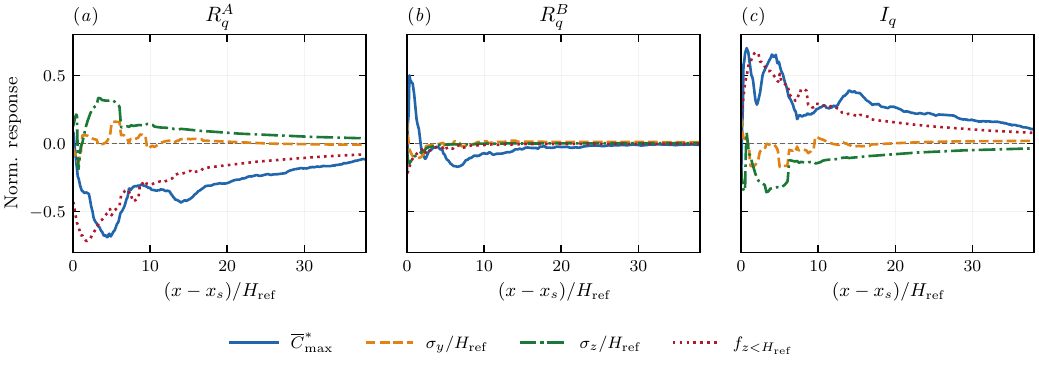}
    \caption{Normalized release-height responses at
    (a) location A, $R_q^A$, and (b) location B,
    $R_q^B$, and (c) their difference, $I_q$.
    The curves represent the maximum mean concentration,
    lateral plume width, vertical plume width, and
    fraction of the cross-sectional concentration
    integral below $H_{\mathrm{ref}}$.
    The horizontal dotted line marks zero.}
    \label{fig:internal_interaction}
\end{figure*}

The sensitivity of urban dispersion to source location
has been associated with the local building arrangement
and the interaction of released scalar with nearby
recirculation regions \citep{Coceal2014,Philips2013}.
The present paired-source comparisons further show
that the local flow environment influences the
effectiveness of changing the release height.
At the street location, raising the source substantially
reduces the near-field concentration peak and the
fraction of scalar within the lower canopy.
The corresponding reductions are weaker at the
wake location, where both releases experience
substantial local redistribution.

These findings suggest that the effectiveness of
increasing release height as a means of reducing
near-ground pollutant concentrations depends on
the surrounding flow environment. The comparison
is restricted to the two source locations considered
here. Equal source-relative distances can correspond
to different positions relative to the downstream
edge of the array, so the observed location dependence
also incorporates differences in the building
configurations encountered along the plume trajectories.

\subsection{Effect of wind direction}
\label{sec:wind_direction}

The preceding analysis demonstrates that the influence
of release height depends on the local flow environment
encountered by the plume. Changes in wind direction can
further modify this environment by altering the alignment
of the approaching flow with the street network and
the sequence of buildings encountered by the scalar.
The resulting changes in plume trajectory and lateral
spreading are examined for three low-level releases,
E1, L1, and L3, at $z_s/H_{\mathrm{ref}}=0.2$.

Three wind incidence angles, $\theta=-15^\circ$,
$0^\circ$, and $+15^\circ$, are considered at a fixed
reference wind speed of
$U_{\mathrm{ref}}=2\,\mathrm{m\,s^{-1}}$.
The emission rate and normalized inflow profile are
identical across the three cases. The building array
and release locations are rotated together relative
to the incoming flow, and the resulting concentration
fields are transformed back to a coordinate system
fixed to the array. This procedure permits direct
comparison of scalar concentrations at identical
locations within the neighborhood.

\begin{figure*}[tbp]\singlespacing\small
    \centering
    \includegraphics[width=\linewidth,
    height=0.76\textheight,keepaspectratio]
    {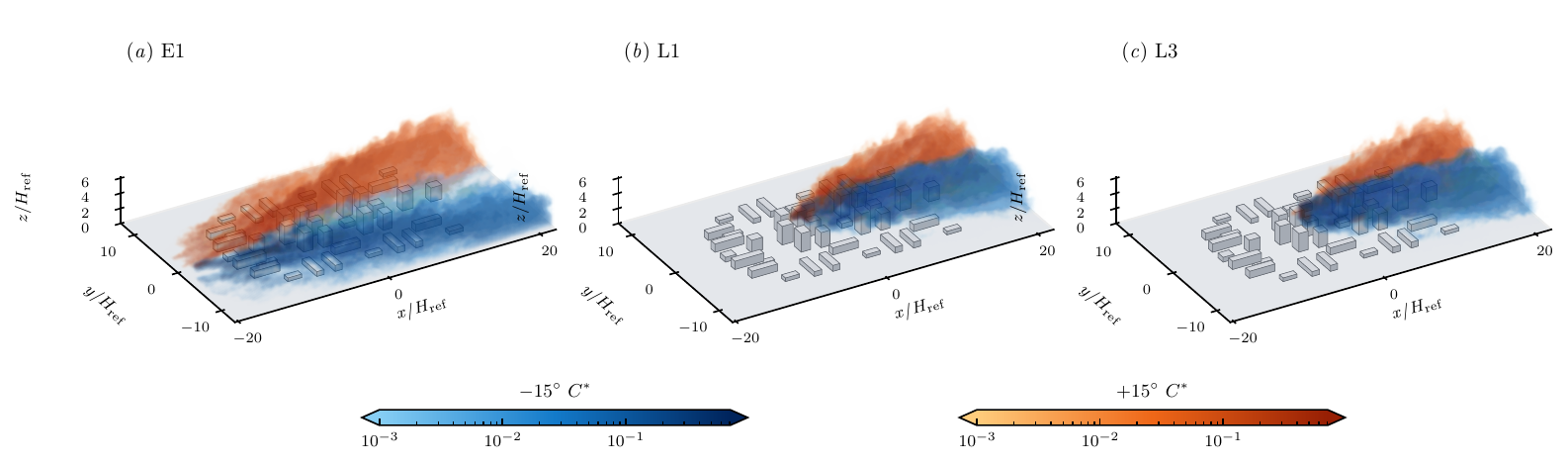}
    \caption{Three-dimensional visualizations of the
    instantaneous normalized scalar concentration $C^*$
    for (a) E1, (b) L1, and (c) L3 at wind incidence
    angles of $-15^\circ$ (blue) and $+15^\circ$
    (orange). The two instantaneous concentration
    fields are superimposed in a coordinate system
    fixed to the building array. Both logarithmic
    color scales have identical limits.}
    \label{fig:wind_direction_3d}
\end{figure*}

Figure~\ref{fig:wind_direction_3d} compares the
instantaneous three-dimensional plume configurations
for the two oblique wind directions. For E1, the
plumes are already laterally displaced before entering
the building array and subsequently encounter different
sequences of buildings and street openings. Their
separation generally increases downstream, producing
substantial differences in the regions of the
neighborhood occupied by the scalar.

For L1 and L3, the two plumes initially overlap near
their respective release locations and progressively
separate as they develop through the array.
The plume configurations exhibit departures from
reflection symmetry about the source-aligned axis
$y=y_s$, particularly near individual buildings.
Such asymmetry is consistent with the sensitivity
of urban dispersion to the alignment of the incident
flow with local streets, where flow channeling and
branching at intersections can redirect scalar away
from the incident wind direction
\citep{Branford2011,Belcher2015}.

A geometric reference trajectory provides a basis
for distinguishing the displacement imposed by the
incident wind from the additional deflection associated
with the building array. In a horizontally uniform
flow aligned with the incident wind direction,
\begin{equation}
    \frac{\Delta y}{H_{\mathrm{ref}}}
    =
    \frac{x-x_s}{H_{\mathrm{ref}}}\tan\theta,
    \label{eq:wind_direction_displacement}
\end{equation}
where $\Delta y=y-y_s$.
For E1, the distance between the source and the
upstream edge of the array is approximately
$3.63H_{\mathrm{ref}}$. At $|\theta|=15^\circ$,
the corresponding lateral displacement is
$0.97H_{\mathrm{ref}}$ at the array entrance.
The two reference trajectories are therefore
separated by approximately $1.95H_{\mathrm{ref}}$
before reaching the first row of buildings.

This initial separation has implications for the
subsequent development of the upstream plume.
A relatively small change in wind direction can
redirect the incoming scalar toward different street
entrances and building wakes, modifying the pathways
available for subsequent transport. For internal
releases, the initial plume development occurs directly
within the heterogeneous canopy flow, where the
surrounding buildings can constrain the lateral
displacement imposed by the approaching wind.

\begin{figure*}[tbp]\singlespacing\small
    \centering
    \includegraphics[width=\linewidth,
    height=0.76\textheight,keepaspectratio]
    {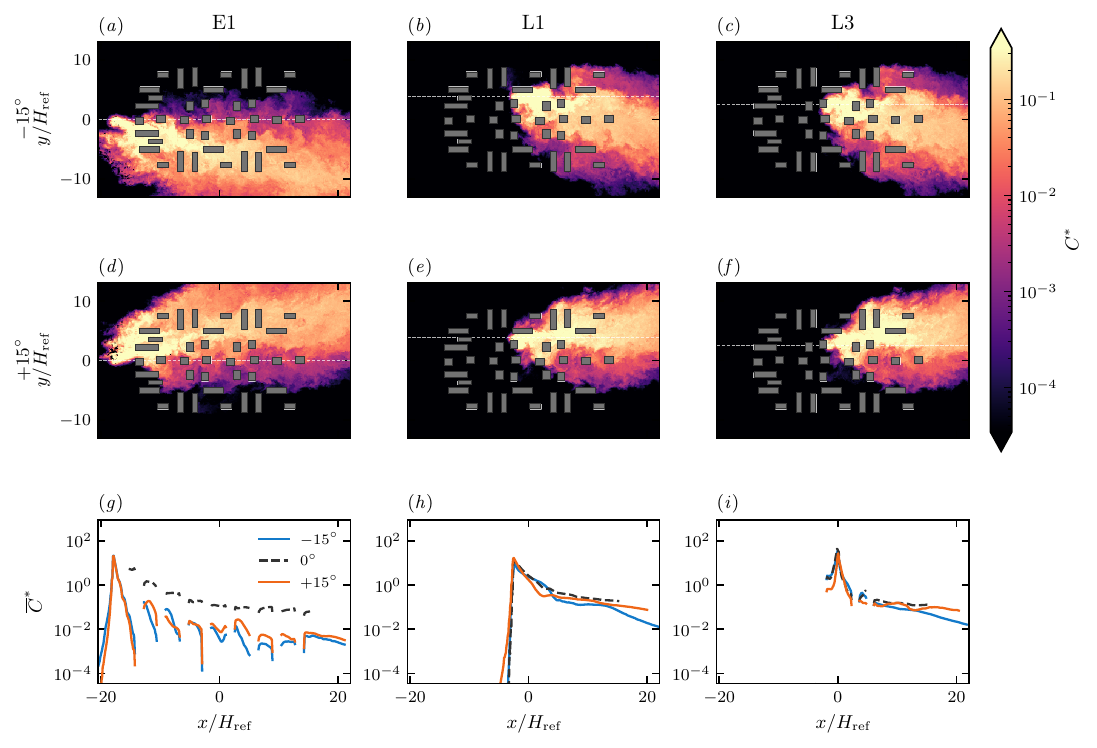}
    \caption{Instantaneous normalized scalar
    concentration $C^*$ at $z/H_{\mathrm{ref}}=0.2$
    for E1, L1, and L3 (columns, left to right) at
    wind incidence angles of (a--c) $-15^\circ$
    and (d--f) $+15^\circ$.
    Panels (g--i) show streamwise profiles of the
    mean normalized concentration $\overline{C}^{*}$
    at pedestrian height ($z=1.7\,\mathrm{m}$)
    along $y=y_s$ for $-15^\circ$ (blue solid),
    $0^\circ$ (black dashed), and $+15^\circ$
    (orange solid). White dashed lines indicate
    the lateral positions of the profiles.
    Gray regions denote building cross-sections.}
    \label{fig:wind_direction_mean}
\end{figure*}

The instantaneous concentration fields at the
release elevation, $z/H_{\mathrm{ref}}=0.2$,
illustrate how changes in the incident wind direction
modify the horizontal distribution of scalar
(figure~\ref{fig:wind_direction_mean}\textit{a}--\textit{f}).
For E1, the two oblique wind directions displace the
plume toward opposite sides of the array, resulting
in substantially different concentration footprints.
For L1 and L3, elevated concentrations initially
occupy the streets surrounding the release locations
before extending into different parts of the
neighborhood. Localized concentration maxima occur
around individual buildings, consistent with scalar
entrainment and redistribution within recirculating
wakes \citep{Coceal2014}.

The mean concentration profiles at pedestrian height,
$z_p=1.7\,\mathrm{m}$
($z_p/H_{\mathrm{ref}}\approx0.087$), reveal a
different sensitivity to wind direction among the
three releases
(figure~\ref{fig:wind_direction_mean}\textit{g}--\textit{i}).
For E1, both oblique wind directions produce
substantially lower concentrations along $y=y_s$
over much of the array than the reference case
at $\theta=0^\circ$. This reduction is consistent
with the displacement of the plume away from the
sampling line. Assessing the associated change in
overall dilution additionally requires information
on the lateral concentration distribution.

For L1 and L3, the three mean concentration profiles
exhibit pronounced maxima near the release locations
and remain comparatively close in the near field.
Differences between wind directions become more
apparent farther downstream as the plumes encounter
different sequences of streets and buildings.
In particular, the profiles for opposite incidence
angles diverge downstream of L3, indicating an
asymmetric response of the local concentration
to changes in wind direction. The dependence of
lateral plume displacement on both source position
and street orientation is consistent with wind-tunnel
observations of dispersion in residential building
arrays \citep{Retter2025}.

To distinguish changes in plume trajectory from
changes in lateral spreading, the lateral centroid
and width of the mean concentration distribution
are evaluated at pedestrian height. At each streamwise
location, these quantities are defined as
\begin{equation}
    y_c(x)=
    \frac{\displaystyle
    \int_{\Omega_f(x)} y\overline{C}(x,y,z_p)\,
    \mathrm{d}y}
    {\displaystyle
    \int_{\Omega_f(x)} \overline{C}(x,y,z_p)\,
    \mathrm{d}y},
    \label{eq:wind_lateral_centroid}
\end{equation}
and
\begin{equation}
    \sigma_y(x)=
    \left[
    \frac{\displaystyle
    \int_{\Omega_f(x)} (y-y_c)^2
    \overline{C}(x,y,z_p)\,\mathrm{d}y}
    {\displaystyle
    \int_{\Omega_f(x)}
    \overline{C}(x,y,z_p)\,\mathrm{d}y}
    \right]^{1/2},
    \label{eq:wind_lateral_width}
\end{equation}
where $\Omega_f(x)$ denotes the fluid portion of
the lateral sampling line at $z_p=1.7\,\mathrm{m}$.
In this subsection, $\sigma_y$ characterizes the
lateral distribution at pedestrian height, whereas
the plume widths in the preceding sections are
evaluated over the entire fluid cross-section.

The departure of the lateral centroid from the
geometric reference trajectory is expressed as
\begin{equation}
    \Delta y_c^* =
    \frac{y_c-y_s}{H_{\mathrm{ref}}}
    -\xi\tan\theta,
    \qquad
    \xi=\frac{x-x_s}{H_{\mathrm{ref}}}.
    \label{eq:wind_centroid_deviation}
\end{equation}
Sections for which the maximum concentration within
the outermost five sampling points at either lateral
boundary exceeds $5\%$ of the section maximum are
excluded to limit the influence of plume truncation.

\begin{figure*}[tbp]\singlespacing\small
    \centering
    \includegraphics[width=\linewidth,
    height=0.76\textheight,keepaspectratio]
    {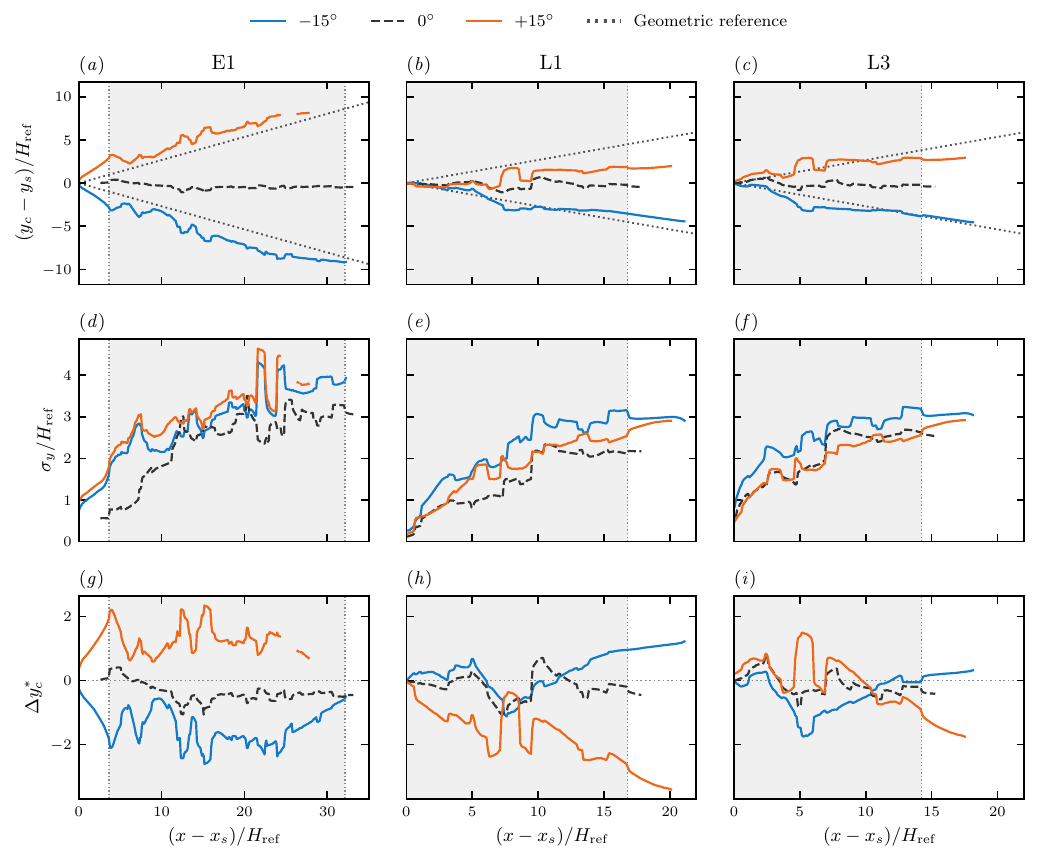}
    \caption{Streamwise development of
    (a--c) the lateral displacement of the plume
    centroid, (d--f) the lateral plume width, and
    (g--i) the departure of the centroid from the
    geometric reference trajectory at pedestrian
    height for E1, L1, and L3 (columns, left to right).
    Blue solid, black dashed, and orange solid lines
    correspond to $\theta=-15^\circ$, $0^\circ$,
    and $+15^\circ$, respectively.
    Gray dotted lines in (a--c) indicate the geometric
    reference trajectories given by
    \eqref{eq:wind_direction_displacement}.
    The shaded regions indicate the streamwise extent
    of the building array relative to each source.
    Vertical dotted lines mark the array boundaries.}
    \label{fig:wind_direction_metrics}
\end{figure*}

The lateral displacement of the plume centroid
exhibits a strong dependence on source location
(figure~\ref{fig:wind_direction_metrics}\textit{a}--\textit{c}).
For E1, the centroids at both oblique wind directions
lie farther from the source-aligned axis than predicted
by the geometric reference trajectories over most
of the sampled region. The maximum departures are
approximately $\Delta y_c^*=-2.61$ and $2.35$ for
$\theta=-15^\circ$ and $+15^\circ$, respectively
(figure~\ref{fig:wind_direction_metrics}\textit{g}).
The magnitudes of these departures generally decrease
toward the downstream end of the sampled region,
indicating a reduction in the additional lateral
deflection accumulated within the array.

The contrasting responses of the upstream and
internal releases become particularly apparent
when the centroid separation between the two
oblique wind directions is compared at equal
source-relative distances. At $\xi\approx15$,
the separation reaches $12.35H_{\mathrm{ref}}$
for E1, compared with $4.76H_{\mathrm{ref}}$ for
L1 and $6.52H_{\mathrm{ref}}$ for L3.
The corresponding geometric prediction is
$8.02H_{\mathrm{ref}}$.
The centroid separation therefore exceeds the
geometric prediction by approximately $54\%$ for E1,
whereas it is smaller by approximately $41\%$ and
$19\%$ for L1 and L3, respectively.

The amplification of centroid separation for E1
is consistent with the interaction between the
initially displaced plumes and different transport
pathways within the array. Once the incoming
plumes enter different streets, flow branching
and deflection around buildings can further
increase their separation. For internal releases,
the surrounding street geometry can initially
constrain the direction of scalar transport,
reducing the sensitivity of the plume trajectory
to the incident wind direction. Such channeling
effects have also been observed in idealized and
residential building arrays
\citep{Branford2011,Retter2025}.

The response of the internal releases is additionally
asymmetric with respect to the sign of the incidence
angle. For L1 at $\xi\approx20$, the magnitude of
the lateral displacement reaches approximately
$79\%$ of the geometric prediction at $-15^\circ$,
but only $37\%$ at $+15^\circ$
(figure~\ref{fig:wind_direction_metrics}\textit{b},\textit{h}).
For L3, the centroid at $+15^\circ$ remains close
to $(y_c-y_s)/H_{\mathrm{ref}}=2.5$ over an extended
streamwise interval, while the centroid at
$-15^\circ$ progressively approaches the geometric
reference trajectory
(figure~\ref{fig:wind_direction_metrics}\textit{c},\textit{i}).
The unequal responses to opposite incidence angles
reflect the asymmetry of the building arrangement
and the associated differences in the transport
pathways available to each plume.

The lateral plume widths exhibit a different
dependence on wind direction
(figure~\ref{fig:wind_direction_metrics}\textit{d}--\textit{f}).
At $\xi\approx10$, the normalized width for E1
increases from $1.81$ at normal incidence to $2.16$
and $2.58$ at $-15^\circ$ and $+15^\circ$,
respectively. These values correspond to increases
of approximately $19\%$ and $43\%$ relative to
normal incidence. For the internal releases,
the plumes are wider at $-15^\circ$ than at
$+15^\circ$ at the same source-relative distance,
with differences of approximately $43\%$ for L1
and $25\%$ for L3. Changes in wind direction
therefore influence both the position of the plume
and the extent of its lateral distribution, with
the magnitude and direction of these responses
depending on source location.

The distinction between plume displacement and
lateral spreading is important for interpreting
pedestrian-level exposure. A reduction in
concentration along a fixed sampling line can
arise from lateral displacement even as the plume
occupies a wider region of the neighborhood.
Moreover, the contrasting centroid separations
for E1, L1, and L3 demonstrate that the same
change in incident wind direction can amplify
or attenuate plume displacement relative to the
geometric prediction. Consequently, estimating
the spatial extent of pollutant exposure requires
consideration of both the incident wind direction
and the local interaction between the plume and
the surrounding building geometry.

\subsection{Physical implications and generality}
\label{sec:physical_implications}

The present results illustrate how spatially
heterogeneous turbulent flows can redistribute
the influence of the initial conditions of a
passive scalar across different spatial
directions. Although the upstream releases
differ only in their vertical position, their
downstream differences are most persistent
in the lateral distribution of scalar.

The near convergence of the vertical plume
centroids, vertical widths and fractions of
scalar below the reference height indicates
a substantial reduction in the sensitivity
of vertical plume geometry to release height.
However, the lateral plume widths retain
appreciable differences beyond the downstream
edge of the canopy. These observations highlight
the distinction between the relaxation of
individual plume statistics and the convergence
of the complete scalar distribution.

The evolution of the local spreading exponents
further demonstrates that a larger plume width
does not necessarily correspond to a larger
relative spreading rate. The downstream plume
geometry reflects both the scalar redistribution
accumulated during passage through the canopy
and the subsequent evolution of the plume in
the recovering flow.

The internal releases provide complementary
evidence of the influence of local flow
conditions. Flow channeling and wake
recirculation modify the transport pathways
available to the scalar and alter the
sensitivity of near-source concentrations
to release height. The response to changes
in incident wind direction similarly depends
on the interaction between the initial plume
trajectory and the surrounding obstacles.

These findings have implications for reduced-order
dispersion models. A representation based solely
on downstream distance and local turbulence
conditions may provide an incomplete description
of plume development when the scalar has previously
encountered strongly heterogeneous flow.
Accounting for the plume dimensions established
at the downstream edge of an obstacle array may
improve predictions of subsequent dispersion.

The quantitative magnitude and downstream
extent of these effects are expected to depend
on canopy morphology, source position and
atmospheric stability. The present simulations
consider a single building arrangement under
neutral stratification. The proposed distinction
between accumulated scalar redistribution and
subsequent spreading provides a framework for
examining the dependence of these effects on
other canopy configurations.

\section{Conclusions}
\label{sec:conclusions}

The effects of release height, source location, and wind
direction on passive-scalar dispersion within and downstream
of a neutrally stratified neighborhood of 40 buildings
were investigated using large-eddy simulations. The
numerical framework combines a GPU-accelerated high-order
discontinuous Galerkin (DG) discretization with immersed
boundaries and local time stepping on a Cartesian octree
mesh. The predicted street-level wind speeds were evaluated
against the AIJ Case C wind-tunnel measurements, yielding
a Pearson correlation coefficient of $0.937$ and a
root-mean-square error of $0.404\,\mathrm{m\,s^{-1}}$
across 120 measurement locations on the fine grid.

For upstream releases, the initial release height determined
how the plumes interacted with building wakes, street-level
flow, and rooftop shear layers. At the reference building
height, the resolved vertical turbulent scalar flux was
predominantly upward over the upstream portion of the array
for the lowest release and predominantly downward within
the array for the highest release. These opposing transport
directions were consistent with the progressive vertical
redistribution of scalar initially released at different
elevations. Meanwhile, the greater interaction of low-level
plumes with the street network and building wakes favored
lateral spreading during the early stages of plume
development.

A principal finding is the directional dependence of the
downstream persistence of release-height effects.
The vertical plume centroids approached approximately
$1.9H_{\mathrm{ref}}$, and the fraction of the
cross-sectional concentration integral below
$H_{\mathrm{ref}}$ approached $0.31$ for all three
upstream releases. At the farthest downstream section,
the vertical plume widths were approximately
$1.28H_{\mathrm{ref}}$, whereas the lateral widths
were $3.27H_{\mathrm{ref}}$, $2.88H_{\mathrm{ref}}$,
and $2.50H_{\mathrm{ref}}$ for E1, E2, and E3,
respectively. The lowest release therefore produced
a plume approximately $31\%$ wider than the highest
release. Although the highest release exhibited a
larger relative lateral growth rate beyond the array,
the differences in lateral width established within
the neighborhood persisted throughout the sampled
downstream region. The resulting dispersion anisotropy
depends on both the cumulative redistribution of scalar
within the building array and the subsequent rates
of plume growth.

For internal releases, the influence of release height
depended strongly on the local flow environment.
The weak and locally reversed streamwise flow at the
wake location was associated with an upstream extension
of the mean concentration field and pronounced
near-source concentration peaks. At the street location,
raising the source from $0.2H_{\mathrm{ref}}$ to
$H_{\mathrm{ref}}$ substantially reduced the near-field
maximum mean concentration and the fraction of scalar
below the reference height. Both responses were weaker
at the wake location beyond the immediate source region.
The wake releases generally produced wider plumes at
equal source-relative distances, while changes in
release height had a comparatively small influence
on lateral width at either location. These findings
suggest that the effectiveness of increasing release
height in reducing near-ground pollutant concentrations
depends on the surrounding building geometry and
the associated local transport mechanisms.

The sensitivity of plume trajectories to wind direction
also varied substantially with source location.
At a source-relative distance of approximately
$15H_{\mathrm{ref}}$, the lateral separation between
pedestrian-level plume centroids for incidence angles
of $\pm15^\circ$ exceeded the geometric prediction
by $54\%$ for the upstream release and fell below
it by $41\%$ and $19\%$ for the street and wake
releases, respectively. For the upstream release,
lateral displacement before entering the array altered
the sequence of buildings and street openings encountered
by the plume. For the internal releases, the surrounding
street geometry constrained the initial transport
pathways. The asymmetric responses to opposite wind
directions further demonstrate the importance of
building arrangement in determining plume trajectories.
The distinction between plume displacement and lateral
spreading is particularly relevant to exposure assessment,
since a reduction in concentration at a fixed location
can occur simultaneously with an increase in the lateral
extent of the affected region.

At a fixed wind direction, the normalized mean
concentration and plume characteristics of E2 exhibited
comparatively weak sensitivity to the reference wind
speed over the Reynolds-number range
$1.30\times10^6$--$5.20\times10^6$.
The relative differences in lateral and vertical plume
widths remained below $1\%$. These results support
the inverse scaling of dimensional mean concentration
with reference wind speed for the configuration
and flow conditions examined.

From a computational perspective, the reference E1
simulation, comprising approximately 50 million solution
points, advanced $9600\,\mathrm{s}$ of physical time
in $4.05\,\mathrm{h}$ on a single NVIDIA GeForce
RTX~4090 GPU. The corresponding ratio of wall-clock
time to simulated physical time was $1.52$.
The combination of high-order spatial discretization,
local mesh refinement, and local time stepping provides
a computational framework for resolving building-scale
flow structures over extended spatial domains and
statistical sampling periods.

The element-local volume operations and face-based
coupling of the DG formulation offer considerable
potential for large-scale parallel simulations on
multi-GPU architectures. Future developments should
address load balancing across octree refinement levels,
communication between computational partitions, and
conservative flux exchange between elements advanced
at different time steps. Quantifying strong and weak
scaling would establish the computational performance
of the method for larger urban domains, finer spatial
resolution, and increasing numbers of simultaneously
transported scalars.

More broadly, the present findings demonstrate that
the persistence of source-dependent dispersion
characteristics is governed by the interaction between
the initial release conditions and the surrounding
urban flow. Extending the analysis to neighborhoods
with different building-height distributions, street
orientations, and atmospheric stability conditions
would help establish the generality of the observed
dispersion mechanisms and improve predictions of
pedestrian-level pollutant exposure.

\section*{Acknowledgments}
The authors acknowledge the Architectural Institute of Japan
(AIJ) Case C wind-tunnel dataset used to assess the predicted
street-level wind speeds.

\section*{Declaration of generative AI and AI-assisted technologies in the writing process}

During the preparation of this manuscript, the authors used
ChatGPT (OpenAI) to improve the language and readability
of the manuscript and to assist with code optimization.
The authors reviewed and verified the resulting text and
code and take full responsibility for the content of the
published article.

\section*{Funding}
This research received no specific grant from any funding
agency, commercial or not-for-profit sectors.

\section*{Declaration of competing interest}
The authors declare no competing interests.

\section*{Data availability statement}
The data supporting the findings of this study are available
from the corresponding author upon reasonable request.

\section*{Author contributions}
W.Z. designed the simulation cases, performed the simulations,
analyzed the results and wrote the original draft. S.L.
developed the numerical algorithm, validated the solver and
contributed to writing, reviewing and editing the manuscript.


\appendix
\counterwithin*{figure}{section}
\counterwithin*{table}{section}


\section{Grid sensitivity analysis}
\label{app:grid_sensitivity}

The octree-based spatial discretization employed in the
present LES introduces abrupt changes in grid resolution
between adjacent refinement levels. These transitions may
affect the resolved turbulence statistics through variations
in the effective filter width and the associated subgrid-scale
contribution \citep{Piomelli2006,Vanella2008}.
Similar effects have been reported in LES of flow and
passive-scalar dispersion within urban-like canopies
\citep{Philips2013}. A grid sensitivity analysis was
therefore conducted with particular emphasis on the
urban canopy region.

Three octree meshes, referred to as the coarse, standard,
and fine grids, were generated with minimum cell sizes
of $\Delta_{\min}=8$, $4$, and $2\,\mathrm{m}$,
respectively (figure~\ref{fig:grid_distribution}).
Local refinement was concentrated around building
surfaces and within the canopy. For the fine grid,
the cell size around the buildings was reduced to
$2\,\mathrm{m}$, while the near-ground cell size outside
the locally refined regions was maintained at
$4\,\mathrm{m}$. The three grids contain approximately
$0.18$, $0.78$, and $1.75$ million cells, respectively.

\begin{figure*}[htbp]\singlespacing\small
    \centering
    \includegraphics[width=\textwidth]
    {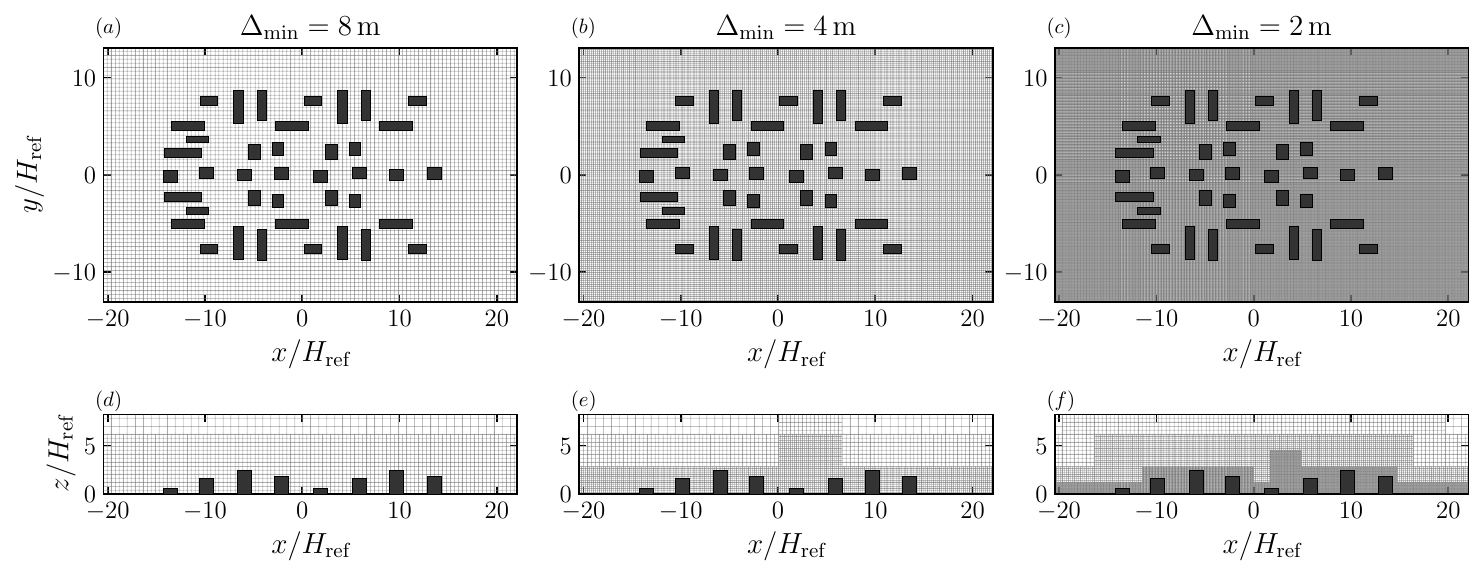}
    \caption{Comparison of the octree meshes with minimum
    cell sizes of (a,d) $8\,\mathrm{m}$,
    (b,e) $4\,\mathrm{m}$ and (c,f) $2\,\mathrm{m}$.
    The upper and lower rows correspond to the horizontal
    section at $z=1.7\,\mathrm{m}$ and the vertical
    section at $y=0$, respectively.}
    \label{fig:grid_distribution}
\end{figure*}

All three simulations were advanced to a physical time
of $4800\,\mathrm{s}$, with the velocity statistics
accumulated over the final $3600\,\mathrm{s}$.
The resulting mean velocity and resolved Reynolds
stresses were horizontally averaged over a common
region encompassing the building array, excluding
the solid regions.

\begin{figure}[htbp]\singlespacing\small
    \centering
    \includegraphics[width=\linewidth]
    {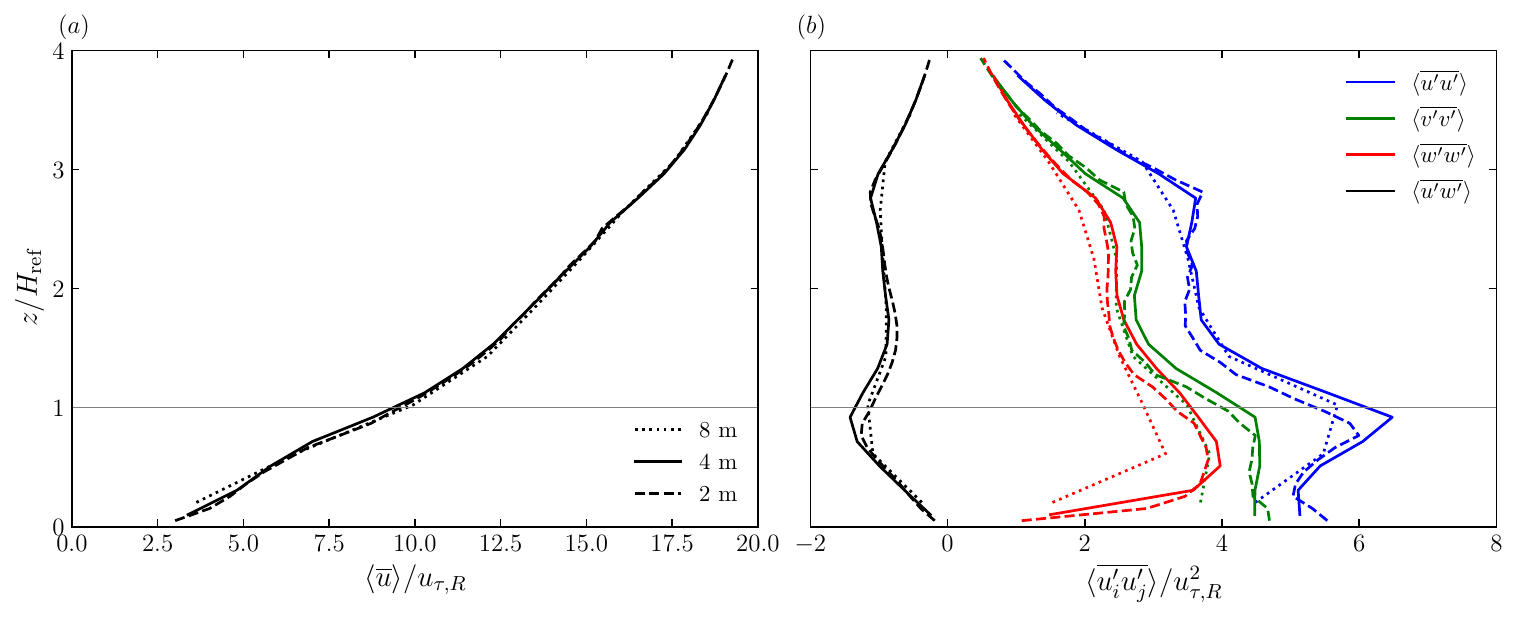}
    \caption{Horizontally averaged profiles of
    (a) mean streamwise velocity and
    (b) resolved Reynolds stresses for the coarse
    (dotted lines), standard (solid lines), and
    fine (dashed lines) grids.}
    \label{fig:grid_velocity_profiles}
\end{figure}

Figure~\ref{fig:grid_velocity_profiles} compares the
velocity statistics obtained with the three grids.
The mean streamwise velocity exhibits relatively weak
sensitivity to spatial resolution.
Taking the fine-grid results as the reference,
the relative $L_2$ differences in the mean velocity
profile are $1.81\,\%$ and $0.89\,\%$ for the
coarse and standard grids, respectively.

The resolved Reynolds stresses exhibit a stronger
dependence on grid resolution.
Refinement from the coarse to the standard grid
reduces the relative differences in the streamwise,
spanwise and vertical normal stresses from
$14.2\,\%$, $17.3\,\%$ and $21.1\,\%$ to
$9.4\,\%$, $8.2\,\%$ and $8.7\,\%$, respectively.
The Reynolds shear stress does not, however,
exhibit a strictly monotonic convergence trend.

Local oscillations are also visible in the
Reynolds stress profiles, particularly in the
horizontal normal stress components.
These oscillations may be associated with the
spatial variation of the effective LES filter width
across octree refinement interfaces.
Nevertheless, contributions from finite-time
statistical sampling and the representation of
the immersed building surfaces cannot be excluded.

The computational cost increases substantially with
grid refinement. The coarse, standard, and fine grids
require approximately $0.25$, $2.03$, and $8.03\,\mathrm{h}$
of wall-clock time, respectively, on a single NVIDIA
GeForce RTX~4090 GPU. Refinement from the standard
to the fine grid increases the computational cost
by approximately a factor of four. Considering the
weak sensitivity of the mean velocity and the improved
agreement of the resolved normal stresses relative to
the coarse grid, the standard grid was selected for
the production simulations. Some sensitivity to grid
resolution remains in the resolved Reynolds stresses.

\section{Wind-speed similarity for the E2 release}
\label{sec:wind_speed_similarity}

The sensitivity of pollutant dispersion to the reference
wind speed is assessed for source E2 at a fixed approach
wind direction. The reference speeds of $1$, $2$ and
$4\,\mathrm{m\,s^{-1}}$ correspond to Reynolds numbers of
$1.30\times10^6$, $2.60\times10^6$ and $5.20\times10^6$,
respectively, based on $H_{\mathrm{ref}}$.
The building geometry, computational grid, source position,
emission rate and normalized inflow profile are held fixed.
The simulation duration and statistical sampling interval
are scaled inversely with the reference wind speed to
maintain equivalent dimensionless time scales.
Wind-speed similarity is evaluated through comparisons
of normalized concentration statistics and cross-sectional
plume characteristics.

For a fixed emission rate and geometry, similarity of the
normalized mean concentration in
\eqref{eq:concentration_scaling} implies
\begin{equation}
    \overline{C}(\boldsymbol{x};U_{\mathrm{ref}})
    \approx
    \frac{U_0}{U_{\mathrm{ref}}}
    \overline{C}(\boldsymbol{x};U_0),
    \label{eq:concentration_similarity}
\end{equation}
where $U_0=2\,\mathrm{m\,s^{-1}}$. For each quantity $q$, the
relative deviation from this reference case is
\begin{equation}
    \varepsilon_q(U_{\mathrm{ref}})
    =
    \frac{\left\|q(U_{\mathrm{ref}})-q(U_0)\right\|_2}
         {\left\|q(U_0)\right\|_2}.
    \label{eq:wind_speed_error}
\end{equation}
For concentration fields, the norm is evaluated over common
fluid points in each horizontal section or subregion.

Figure~\ref{fig:wind_speed_profiles}\textit{a},\textit{b}
compares the streamwise centerline profiles of the
normalized mean concentration and root-mean-square
(RMS) concentration fluctuations. Across the complete
horizontal sections, the relative deviations in the
normalized mean concentration range from $0.69\%$
to $4.86\%$. The deviations remain below $1\%$ at
the release elevation and below $3.1\%$ downstream
of the array at all three sampled heights.
The corresponding deviations in RMS concentration
fluctuations range from $3.86\%$ to $10.13\%$.
Larger relative deviations occur upstream of the
array below the release height, where the low reference
concentration increases the sensitivity of the relative
error metric.

The cross-sectional plume characteristics also exhibit
weak sensitivity to wind speed
(figure~\ref{fig:wind_speed_profiles}\textit{c}--\textit{f}).
Of the 36 comparisons involving six plume characteristics,
three streamwise regions, and two wind speeds relative
to the reference case, 30 yield deviations below $1\%$.
The relative deviations in both lateral and vertical
plume widths remain below $1\%$. The largest deviation
among the six plume characteristics, $2.50\%$, occurs
within the array for the fraction of the cross-sectional
concentration integral below $H_{\mathrm{ref}}$.
These results support the inverse scaling of the
dimensional mean concentration with reference wind
speed for E2 over the range of conditions examined.

\begin{figure}[tbp]\singlespacing\small
    \centering
    \includegraphics[width=\linewidth,height=0.76\textheight,keepaspectratio]
    {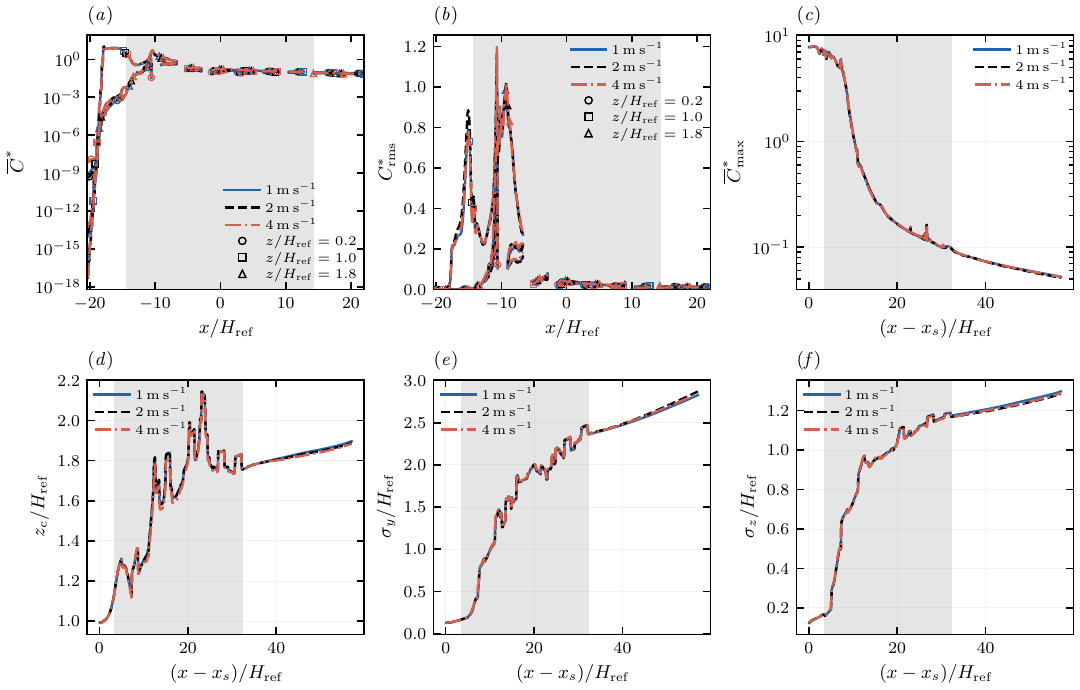}
    \caption{Comparison of plume characteristics for E2
    at reference wind speeds of $1$, $2$, and
    $4\,\mathrm{m\,s^{-1}}$. Panels (a,b) show streamwise
    centerline profiles of the normalized mean concentration
    and RMS concentration fluctuations, respectively,
    at $z/H_{\mathrm{ref}}=0.2$, $1.0$, and $1.8$.
    Panels (c--f) show the normalized maximum mean
    concentration, vertical plume centroid, lateral plume
    width, and vertical plume width, respectively.
    Shading indicates the streamwise extent of the
    building array.}
    \label{fig:wind_speed_profiles}
\end{figure}

\section{Computational cost}
\label{sec:computational_efficiency}

Figure~\ref{fig:computational_efficiency} summarizes
the computational cost of four neighborhood simulations
performed on a single NVIDIA GeForce RTX~4090 GPU.
Each simulation covers $9600\,\mathrm{s}$ of physical
time. The E1 simulation requires $4.05\,\mathrm{h}$
of wall-clock time, corresponding to a wall-clock
to physical time ratio of $1.52$.
The paired-source simulations E2--E3, L1--L2,
and L3--L4 require $7.65$, $7.67$, and
$7.67\,\mathrm{h}$, respectively, with corresponding
ratios of $2.87$, $2.88$, and $2.88$.
The mean wall-clock time per reported time step
is $11.90\,\mathrm{ms}$ for E1 and ranges from
$22.51$ to $22.55\,\mathrm{ms}$ for the three
paired-source simulations.

\begin{figure}[tbp]\singlespacing\small
    \centering
    \includegraphics[width=0.9\linewidth,
    height=0.76\textheight,keepaspectratio]
    {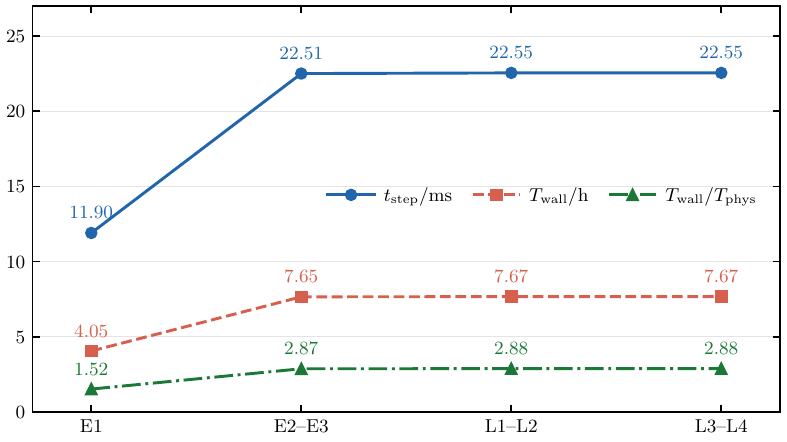}
    \caption{Computational cost of the neighborhood
    simulations on a single NVIDIA GeForce RTX~4090
    GPU. Blue circles indicate the mean wall-clock
    time per reported time step, $t_{\mathrm{step}}$ (ms),
    red squares indicate the total wall-clock time,
    $T_{\mathrm{wall}}$ (h), and green triangles
    indicate the ratio of wall-clock time to simulated
    physical time, $T_{\mathrm{wall}}/T_{\mathrm{phys}}$.}
    \label{fig:computational_efficiency}
\end{figure}


\bibliographystyle{elsarticle-num-names}
\bibliography{reference}

@article{Mitkov2022,
  author  = {Mitkov, R. and Pantusheva, M. and
             Naserentin, V. and Hristov, P. O. and
             Wastberg, D. and Hunger, F. and
             Mark, A. and Petrova-Antonova, D. and
             Edelvik, F. and Logg, A.},
  title   = {Using the Octree Immersed Boundary Method
             for urban wind {CFD} simulations},
  journal = {IFAC-PapersOnLine},
  volume  = {55},
  number  = {11},
  pages   = {179--184},
  year    = {2022},
  doi     = {10.1016/j.ifacol.2022.08.069}
}

@article{Laughton2021,
  author  = {Laughton, E. and Tabor, G. and Moxey, D.},
  title   = {A comparison of interpolation techniques
             for non-conformal high-order discontinuous
             {Galerkin} methods},
  journal = {Computer Methods in Applied Mechanics
             and Engineering},
  volume  = {381},
  pages   = {113820},
  year    = {2021},
  doi     = {10.1016/j.cma.2021.113820}
}

@article{Piomelli2006,
  author  = {Piomelli, U. and Terracol, M. and Sagaut, P.},
  title   = {On the representation of the subgrid-scale
             stresses in non-uniform grids},
  journal = {Journal of Turbulence},
  year    = {2006},
  volume  = {7},
  pages   = {N10}
}

@article{Vanella2008,
  author  = {Vanella, M. and Piomelli, U. and Balaras, E.},
  title   = {Effect of grid discontinuities on large-eddy
             simulation statistics and flow fields},
  journal = {Journal of Turbulence},
  year    = {2008},
  volume  = {9},
  pages   = {N43}
}

@article{Raupach1996,
  author  = {Raupach, M. R. and Finnigan, J. J. and Brunet, Y.},
  title   = {Coherent eddies and turbulence in vegetation canopies:
             the mixing-layer analogy},
  journal = {Boundary-Layer Meteorology},
  year    = {1996},
  volume  = {78},
  pages   = {351--382},
  doi     = {10.1007/BF00120941}
}

@article{FackrellRobins1982,
  author  = {Fackrell, J. E. and Robins, A. G.},
  title   = {Concentration fluctuations and fluxes in plumes from
             point sources in a turbulent boundary layer},
  journal = {Journal of Fluid Mechanics},
  year    = {1982},
  volume  = {117},
  pages   = {1--26},
  doi     = {10.1017/S0022112082001499}
}

@article{Shig2026,
  author  = {Shig, Lior and Babin, Valery and
             Bohbot-Raviv, Yardena and Liberzon, Alexander},
  title   = {Turbulent passive scalar transport at the canopy
             interface: the role of sweeps and ejections},
  journal = {Journal of Fluid Mechanics},
  year    = {2026},
  volume  = {1039},
  pages   = {A52},
  doi     = {10.1017/jfm.2026.11853}
}

@techreport{FEMA2022,
  author      = {{Federal Emergency Management Agency}},
  title       = {Key Planning Factors and Considerations for Response to and Recovery from a Chemical Incident},
  institution = {Federal Emergency Management Agency},
  year        = {2022},
  url         = {https://www.fema.gov/sites/default/files/documents/fema_chemical-incident-kpf-2022.pdf}
}

@techreport{UNDESA2025,
  author      = {{United Nations Department of Economic and Social Affairs, Population Division}},
  title       = {World Urbanization Prospects 2025: Summary of Results},
  institution = {United Nations},
  year        = {2025},
  url         = {https://www.un.org/development/desa/pd/content/world-urbanization-prospects-2025-summary-results}
}

@misc{WHO2024,
  author       = {{World Health Organization}},
  title        = {Ambient (Outdoor) Air Pollution},
  year         = {2024},
  howpublished = {Fact sheet},
  url          = {https://www.who.int/news-room/fact-sheets/detail/ambient-(outdoor)-air-quality-and-health}
}

@book{IPCC2021,
  author    = {{IPCC}},
  title     = {Climate Change 2021: The Physical Science Basis},
  publisher = {Cambridge University Press},
  year      = {2021},
  url       = {https://www.ipcc.ch/report/ar6/wg1/}
}

@article{Branford2011,
  author  = {Branford, Simon and Coceal, Omduth and Thomas, T. Glyn and Belcher, Stephen E.},
  title   = {Dispersion of a point-source release of a passive scalar through an urban-like array for different wind directions},
  journal = {Boundary-Layer Meteorology},
  year    = {2011},
  volume  = {139},
  number  = {3},
  pages   = {367--394},
  doi     = {10.1007/s10546-011-9589-1}
}

@article{Coceal2014,
  author  = {Coceal, Omduth and Goulart, Elisa V. and Branford, Simon and Thomas, T. Glyn and Belcher, Stephen E.},
  title   = {Flow structure and near-field dispersion in arrays of building-like obstacles},
  journal = {Journal of Wind Engineering and Industrial Aerodynamics},
  year    = {2014},
  volume  = {125},
  pages   = {52--68},
  doi     = {10.1016/j.jweia.2013.11.013}
}

@article{Belcher2015,
  author  = {Belcher, S. E. and Coceal, O. and Goulart, E. V. and Rudd, A. C. and Robins, A. G.},
  title   = {Processes controlling atmospheric dispersion through city centres},
  journal = {Journal of Fluid Mechanics},
  year    = {2015},
  volume  = {763},
  pages   = {51--81},
  doi     = {10.1017/jfm.2014.661}
}

@article{Philips2013,
  author  = {Philips, D. A. and Rossi, R. and Iaccarino, G.},
  title   = {Large-eddy simulation of passive scalar dispersion in an urban-like canopy},
  journal = {Journal of Fluid Mechanics},
  year    = {2013},
  volume  = {723},
  pages   = {404--428},
  doi     = {10.1017/jfm.2013.135}
}

@article{Tomas2017,
  author  = {Tomas, J. M. and Eisma, H. E. and Pourquie, M. J. B. M. and Elsinga, G. E. and Jonker, H. J. J. and Westerweel, J.},
  title   = {Pollutant dispersion in boundary layers exposed to rural-to-urban transitions: Varying the spanwise length scale of the roughness},
  journal = {Boundary-Layer Meteorology},
  year    = {2017},
  volume  = {163},
  pages   = {225--251},
  doi     = {10.1007/s10546-016-0226-x}
}

@article{Fuka2018,
  author  = {Fuka, Vladim{\'i}r and Xie, Zheng-Tong and Castro, Ian P. and Hayden, Paul and Carpentieri, Matteo and Robins, Alan G.},
  title   = {Scalar fluxes near a tall building in an aligned array of rectangular buildings},
  journal = {Boundary-Layer Meteorology},
  year    = {2018},
  volume  = {167},
  number  = {1},
  pages   = {53--76},
  doi     = {10.1007/s10546-017-0308-4}
}

@article{Lim2022,
  author  = {Lim, H. D. and Hertwig, Denise and Grylls, Tom and Gough, Hannah and van Reeuwijk, Maarten and Grimmond, Sue and Vanderwel, Christina},
  title   = {Pollutant dispersion by tall buildings: Laboratory experiments and large-eddy simulation},
  journal = {Experiments in Fluids},
  year    = {2022},
  volume  = {63},
  pages   = {92},
  doi     = {10.1007/s00348-022-03439-0}
}

@article{Retter2025,
  author  = {Retter, Jonathan and Heist, David and Owen, R. Chris and Pirhalla, Michael and Odom, Terrance and Brouwer, Lydia},
  title   = {Neutral boundary layer urban dispersion in scaled uniform and nonuniform residential building arrays},
  journal = {Boundary-Layer Meteorology},
  year    = {2025},
  volume  = {191},
  pages   = {2},
  doi     = {10.1007/s10546-024-00891-9}
}

@article{Yang2023,
  author  = {Yang, Mingyu and Oh, Geunwoo and Xu, Tiantian and Kim, Jungwoo and Kang, Ji-Hoon and Choi, Jung-Il},
  title   = {Multi-{GPU}-based real-time large-eddy simulations for urban microclimate},
  journal = {Building and Environment},
  year    = {2023},
  volume  = {245},
  pages   = {110856},
  doi     = {10.1016/j.buildenv.2023.110856}
}

@article{NicoudDucros1999,
  author  = {Nicoud, F. and Ducros, F.},
  title   = {Subgrid-scale stress modelling based on
             the square of the velocity gradient tensor},
  journal = {Flow, Turbulence and Combustion},
  volume  = {62},
  pages   = {183--200},
  year    = {1999},
  doi     = {10.1023/A:1009995426001}
}

@inproceedings{Nonomura2003,
  author    = {Nonomura, Y. and Kobayashi, N. and Tominaga, Y. and Mochida, A.},
  title     = {The cross comparison of {CFD} prediction for flow field around building blocks (part 3)},
  booktitle = {Summaries to Technical Papers of Annual Meeting, Japan Association for Wind Engineering},
  year      = {2003},
  pages     = {41},
  doi       = {10.14887/jaweam.2003.0.41.0}
}

@article{dgcase-CockburnShu1989,
  author  = {Cockburn, Bernardo and Shu, Chi-Wang},
  title   = {{TVB} {Runge--Kutta} local projection discontinuous {Galerkin} finite element method for conservation laws {II}: general framework},
  journal = {Mathematics of Computation},
  year    = {1989},
  volume  = {52},
  number  = {186},
  pages   = {411--435},
  doi     = {10.1090/S0025-5718-1989-0983311-4}
}

@article{dgcase-CockburnShu1998Systems,
  author  = {Cockburn, Bernardo and Shu, Chi-Wang},
  title   = {The {Runge--Kutta} discontinuous {Galerkin} method for conservation laws {V}: multidimensional systems},
  journal = {Journal of Computational Physics},
  year    = {1998},
  volume  = {141},
  number  = {2},
  pages   = {199--224},
  doi     = {10.1006/jcph.1998.5892}
}

@article{dgcase-CockburnShu1998Diffusion,
  author  = {Cockburn, Bernardo and Shu, Chi-Wang},
  title   = {The local discontinuous {Galerkin} method for time-dependent convection--diffusion systems},
  journal = {SIAM Journal on Numerical Analysis},
  year    = {1998},
  volume  = {35},
  number  = {6},
  pages   = {2440--2463},
  doi     = {10.1137/S0036142997316712}
}

@misc{dgcase-NonomuraEtAl2025CaseC,
  author       = {Nonomura, Yoshitami and Tominaga, Yoshihide and Kikumoto, Hideki and Okaze, Tsubasa},
  year         = {2025},
  title        = {{AIJ UWE} Benchmark Dataset -- Case {C} (Blocks): Wind Tunnel Experiment for Flow within Simple Building Blocks},
  howpublished = {\href{https://doi.org/10.5281/zenodo.15401792}{Zenodo, version 1}},
  doi          = {10.5281/zenodo.15401792}
}

@article{dgcase-KikumotoEtAl2026,
  author  = {Kikumoto, H. and Okaze, T. and Yoshie, R. and Tachibana, T. and Ishihara, T. and Nonomura, Y. and Kiyota, N. and Kondo, H. and Mochida, A. and Tominaga, Y.},
  title   = {Comprehensive experimental database for validating {CFD} simulations in urban wind environment: benchmark cases curated by the {Architectural Institute of Japan}},
  journal = {Japan Architectural Review},
  year    = {2026},
  volume  = {9},
  number  = {1},
  pages   = {e70083},
  doi     = {10.1002/2475-8876.70083}
}

@misc{dgcase-Eddy3DCaseC2026,
  author       = {{Eddy3D-Dev}},
  year         = {2026},
  title        = {{AIJ} Case {C}: {OpenFOAM} 12 validation data},
  howpublished = {\href{https://github.com/Eddy3D-Dev/AIJ-Data-Validation/blob/92e1902cabfd95cdde5a37e6668ee1bf1bf37a29/docs/api/cases/C/pairs/openfoam12-realizableKE.csv}{Eddy3D-Dev dataset, revision 92e1902c}}
}

@misc{dgcase-LiuZhangLuanLiu2026,
  author       = {Liu, Shihao and Zhang, Keli and Luan, Yuning and Liu, Kai},
  title        = {A conservative time-accurate local time-stepping {DG} scheme based on a weakly compressible model for unsteady low-{Mach}-number flows},
  year         = {2026},
  howpublished = {Preprint, \href{https://arxiv.org/abs/2606.22820}{arXiv:2606.22820}},
  doi          = {10.48550/arXiv.2606.22820},
  url          = {https://arxiv.org/abs/2606.22820}
}

@inproceedings{dgcase-LiuZhangQin2026,
  author    = {Liu, Shihao and Zhang, Keli and Qin, Xueyu},
  title     = {A time-accurate local time-stepping {DG} scheme with a multistep, multistage continuous-explicit temporal predictor},
  booktitle = {13th International Conference on Computational Fluid Dynamics},
  address   = {Milan, Italy},
  year      = {2026},
  url       = {https://easychair.org/smart-program/ICCFD13/Paper_297.pdf},
  note      = {Paper \href{https://easychair.org/smart-program/ICCFD13/Paper_297.pdf}{ICCFD13-2026-297}}
}

@article{dgcase-Kou2022,
  author  = {Kou, Jiaqing and Joshi, Saumitra and {Hurtado-de-Mendoza}, Aurelio and Puri, Kunal and Hirsch, Charles and Ferrer, Esteban},
  title   = {Immersed boundary method for high-order flux reconstruction based on volume penalization},
  journal = {Journal of Computational Physics},
  volume  = {448},
  pages   = {110721},
  year    = {2022},
  doi     = {10.1016/j.jcp.2021.110721},
  note    = {\href{https://doi.org/10.1016/j.jcp.2021.110721}{doi:10.1016/j.jcp.2021.110721}}
}

@book{dgcase-Toro2009,
  author    = {Toro, Eleuterio F.},
  title     = {Riemann Solvers and Numerical Methods for Fluid Dynamics: A Practical Introduction},
  edition   = {3rd},
  publisher = {Springer},
  address   = {Berlin},
  year      = {2009},
  doi       = {10.1007/b79761}
}

@incollection{dgcase-GassnerHindenlangMunz2011LTS,
  author    = {Gassner, Gregor J. and Hindenlang, Florian and Munz, Claus-Dieter},
  title     = {A {Runge--Kutta} based discontinuous {Galerkin} method with time accurate local time stepping},
  booktitle = {Adaptive High-Order Methods in Computational Fluid Dynamics},
  publisher = {World Scientific},
  pages     = {95--118},
  year      = {2011},
  doi       = {10.1142/9789814313193_0004}
}

@article{dgcase-GassnerDumbserHindenlangMunz2011JCP,
  author  = {Gassner, Gregor and Dumbser, Michael and Hindenlang, Florian and Munz, Claus-Dieter},
  title   = {Explicit one-step time discretizations for discontinuous {Galerkin} and finite volume schemes based on local predictors},
  journal = {Journal of Computational Physics},
  volume  = {230},
  number  = {11},
  pages   = {4232--4247},
  year    = {2011},
  doi     = {10.1016/j.jcp.2010.10.024}
}

@article{dgcase-ZanottiEtAl2015ComputFluids,
  author  = {Zanotti, Olindo and Fambri, Francesco and Dumbser, Michael and Hidalgo, Arturo},
  title   = {Space--time adaptive {ADER} discontinuous {Galerkin} finite element schemes with a posteriori sub-cell finite volume limiting},
  journal = {Computers \& Fluids},
  volume  = {118},
  pages   = {204--224},
  year    = {2015},
  doi     = {10.1016/j.compfluid.2015.06.020}
}

@article{dgcase-DumbserEtAl2008JCP,
  author  = {Dumbser, Michael and Balsara, Dinshaw S. and Toro, Eleuterio F. and Munz, Claus-Dieter},
  title   = {A unified framework for the construction of one-step finite volume and discontinuous {Galerkin} schemes on unstructured meshes},
  journal = {Journal of Computational Physics},
  volume  = {227},
  number  = {18},
  pages   = {8209--8253},
  year    = {2008},
  doi     = {10.1016/j.jcp.2008.05.025}
}

@article{dgcase-OwrenZennaro1992,
  author  = {Owren, Brynjulf and Zennaro, Marino},
  title   = {Derivation of efficient, continuous, explicit {Runge--Kutta} methods},
  journal = {SIAM Journal on Scientific and Statistical Computing},
  volume  = {13},
  number  = {6},
  pages   = {1488--1501},
  year    = {1992},
  doi     = {10.1137/0913084}
}

\end{document}